\PassOptionsToPackage{hidelinks}{hyperref}
\documentclass[a4paper,UKenglish,nolineno]{socg-lipics-v2021}

\hideLIPIcs
\AtBeginDocument{\hypersetup{pdfsubject={}}}

\usepackage{xcolor}
\usepackage{todonotes}
\usepackage[hidelinks]{hyperref}
\hypersetup{
    colorlinks=true,
    linkcolor=blue,
    urlcolor=blue,
    citecolor=blue
}
\usepackage{thmtools}

\usepackage{placeins}
\usepackage{cite}
\usepackage{subcaption}

\usepackage{tikz}
\usetikzlibrary{positioning,arrows.meta,calc}
\definecolor{pancake}{RGB}{90,150,220}

\renewenvironment{claimproof}[1][Proof of claim]
  {\begin{proof}[#1]}
  {\end{proof}}
\newcommand{\iocp}{\operatorname{iocp}}
\newcommand{\OPT}{\operatorname{OPT}}
\newcommand{\VC}{\operatorname{VC}}
\newcommand{\ceil}[1]{\lceil #1\rceil}
\newcommand{\floor}[1]{\lfloor #1\rfloor}
\title{A Deterministic EPTAS for Maximum Clique on Disk and Unit-Ball Graphs}
\titlerunning{Deterministic EPTAS for Maximum Clique on Disk and Unit-Ball Graphs}

\author{Sandip Das}
{Indian Statistical Institute, Kolkata, India}
{sandip.das69@gmail.com}
{0000-0001-7565-8593}
{}

\author{Soura Sena Das}
{Indian Statistical Institute, Kolkata, India}
{sourasenad@gmail.com}
{}
{}

\author{Sk Samim Islam}
{University of Electronic Science and Technology of China, Chengdu, China}
{samimislam08@gmail.com}
{0009-0007-8974-5920}
{}

\authorrunning{S. Das, S.S. Das, S. S. Islam}
\Copyright{Sandip Das, Soura Sena Das, and Sk Samim Islam}

\ccsdesc[100]{Theory of computation~Approximation algorithms analysis}
\ccsdesc[100]{Theory of computation~Computational geometry}
\keywords{maximum clique, disk graphs, unit-ball graphs, VC dimension, deterministic algorithms}

\EventEditors{}
\EventNoEds{0}
\EventLongTitle{}
\EventShortTitle{}
\EventAcronym{}
\EventYear{2027}
\EventDate{}
\EventLocation{}
\EventLogo{}
\SeriesVolume{XX}
\ArticleNo{XX}

\begin{document}
\maketitle

\begin{abstract}
The computational complexity of Maximum Clique on disk graphs has remained open for more than three decades, making it one of the central open problems in the literature.
Bonnet, Giannopoulos, Kim, Rz\k{a}\.{z}ewski, and Sikora obtained a QPTAS for disk graphs. Subsequently, Bonamy and co-authors
obtained a randomized EPTAS and a deterministic PTAS for disk graphs
and three-dimensional unit-ball graphs,
and posed the question of whether a deterministic EPTAS exists for
the same graph classes. We answer this question affirmatively. We give a deterministic EPTAS for Maximum Clique on disk graphs and three-dimensional unit-ball graphs, even if a geometric representation is not given. 

Furthermore, Grelier  conjectured that the
induced odd cycle packing number of the complements of graphs
in $\Pi^3$, a geometric superclass of disk graphs and
three-dimensional unit-ball graphs, is bounded by a universal
constant. We disprove this conjecture by constructing a family
of graphs in $\Pi^3$ whose complements have arbitrarily large
induced odd cycle packing numbers. We also obtain a deterministic
EPTAS for Maximum Clique on graphs in $\Pi^3$ whose complements
have bounded induced odd cycle packing number.

\end{abstract}

\section{Introduction}\label{sec:introduction}

An \emph{intersection graph} has one vertex for each object in an indexed family and an edge between two distinct vertices exactly when the corresponding objects intersect. A \emph{disk graph} is the intersection graph of closed disks in the plane, where the radii may differ. A \emph{three-dimensional unit-ball graph} is the intersection graph of closed balls of unit radius in $\mathbb R^3$. A \emph{clique} is a set of pairwise adjacent vertices. The \emph{clique number} $\omega(G)$ is the maximum cardinality of a clique in $G$. The Maximum Clique problem asks for a clique of largest cardinality in a given graph $G$, and we write $\OPT=\omega(G)$ for the optimum value of the input instance.

Throughout the main part of the paper, graphs are unweighted. We assume that the input graph belongs to the graph class under consideration. Our algorithms use only the input graph and do not require or construct a geometric representation. We write $n$ for the number of vertices. For a maximization problem, a polynomial-time approximation
scheme (PTAS) returns a feasible solution of value at least
$(1-\epsilon)\OPT$ for every $0<\epsilon<1$ in time
$n^{f(1/\epsilon)}$, where $f$ is a computable function.
An efficient polynomial-time approximation scheme (EPTAS)
achieves the same approximation guarantee in time
$f(1/\epsilon)n^C$, where $f$ is a computable function
and $C$ is a constant independent of $\epsilon$.

Maximum Clique is known to be NP-hard on string
graphs~\cite{middendorf1992} and even on segment
intersection graphs~\cite{cabello2013}. However, the computational complexity of Maximum Clique on disk
graphs has remained open for more than three decades,
despite significant progress on several related geometric
graph classes. Clark, Colbourn, and Johnson~\cite{clark1990}
gave a polynomial-time algorithm for Maximum Clique on
unit-disk graphs when a geometric representation is given. Raghavan and Spinrad~\cite{raghavan2003} subsequently
showed that a maximum clique in a unit-disk graph can be
computed in polynomial time even without a geometric
representation.

An important step towards understanding Maximum Clique on
disk graphs was taken by Bonnet, Giannopoulos, Kim,
Rz\k{a}\.{z}ewski, and Sikora~\cite{bonnet2018}, who  obtained a quasi-polynomial-time approximation scheme
and an exact subexponential-time algorithm.
Bonamy and co-authors~\cite{bonamy2018,bonamy2021} obtained a
randomized EPTAS and a deterministic PTAS for both disk
graphs and three-dimensional unit-ball graphs.
Their approximation schemes do not require a geometric
representation. They also showed that Maximum Clique is
NP-hard on three-dimensional ball graphs and four-dimensional
unit-ball graphs. However, the computational complexity
of Maximum Clique on three-dimensional unit-ball graphs
remains open.

Another direction of research concerns extending the
approximation schemes for Maximum Clique to more general
geometric graph classes. Grelier~\cite{grelier2020,grelier2022}
introduced geometric superclasses of disk graphs and unit-ball
graphs. In particular, the class $\Pi^3$ contains both disk
graphs and three-dimensional unit-ball graphs.
Grelier conjectured that the induced odd cycle packing
number of the complements of graphs in $\Pi^3$ is bounded
by a universal constant and showed that this conjecture
would imply a randomized EPTAS for Maximum Clique on
$\Pi^3$, even without a geometric representation. We disprove this conjecture by constructing a family of
graphs in $\Pi^3$ whose complements have arbitrarily large
induced odd cycle packing numbers.

More recently, Keil and Mondal~\cite{keil2025} obtained
exact polynomial-time algorithms for Maximum Clique on
disk graphs with a fixed number of distinct radii.
Their three-dimensional result requires additional
conditions on the centers of the balls.
Gao, Gawrychowski, Giannopoulos, Mulzer, Singh, Staals,
and Zehavi~\cite{gao2026} gave near-linear-time randomized
approximation algorithms for unit-disk graphs and
parameterized approximation algorithms for disk graphs
with a fixed number of radii.
These algorithms require geometric representations.

Despite these developments, the question of obtaining a
deterministic EPTAS for Maximum Clique on disk graphs and
three-dimensional unit-ball graphs remained open.
Bonamy and co-authors~\cite{bonamy2021,bonamy2018}, who gave a randomized
EPTAS for these graph classes, explicitly asked whether
their EPTAS can be derandomized.
We answer this question affirmatively by giving a
deterministic EPTAS for Maximum Clique on both graph
classes, even if a geometric representation is not given.

\subsection{Our contribution}\label{sec:contribution}
For a graph $H$, write $\alpha(H)$ for its independence
number, $\VC(H)$ for the VC dimension of its open-neighborhood set system,
and $\iocp(H)$ for the maximum number of vertex-disjoint odd cycles with no
edges between distinct cycles. Formal definitions appear in
Section~\ref{sec:preliminaries}.

Dvo\v{r}\'ak and Pek\'arek~\cite{dvorak2023} gave a randomized algorithm that,
for an $n$-vertex graph $H$ with $\iocp(H)\leq i$ and $0<\tau<1$, finds an
independent set of size at least $\alpha(H)-\tau n$ with probability at least
$1-1/e$ (where
$e$ is the base of the natural logarithm) in time $O_{i,\tau}(n^{i+4})$.
In our first result, we use bounded VC dimension to obtain a deterministic
additive approximation with a polynomial exponent independent of $d$ and $i$.

\begin{restatable}{theorem}{additivetheorem}\label{thm:additive}
For fixed integers $d,i\geq1$, let $H$ be an $n$-vertex graph with
$\VC(H)\leq d$ and $\iocp(H)\leq i$. Given $H$ and $0<\tau<1$, one can deterministically find an independent set
of size at least $\alpha(H)-\tau n$ in time
\begin{linenomath}
$$
2^{O_{d,i}(\tau^{-3}\log(2/\tau))}n^{O(1)}.
$$
\end{linenomath}
\end{restatable}

The algorithm keeps $n=|V(H)|$ fixed throughout its recursion. In a current
induced subgraph $F$, it constructs a small set of representatives for the
vertices whose degree is at least $\delta n$. Bounded VC dimension ensures
that each such vertex $u$ has a representative $r$ with
$|N_F(u)\triangle N_F(r)|\leq\eta n$, where $\delta$ and $\eta$ depend only
on $\tau$ and $i$. If a maximum independent set contains $u$, then
$1+\alpha(F-N_F[r])\geq\alpha(F)-\eta n$. The algorithm branches on all representatives.
Each recursive call deletes at least $\delta n$ vertices, so the recursion
depth is at most $1/\delta$. It also considers the graph obtained by
removing all vertices of degree at least $\delta n$. In this graph, it
deletes the closed neighborhoods of short odd cycles and applies the
large-odd-girth algorithm of Dvo\v{r}\'ak and Pek\'arek~\cite{dvorak2023}.
The choices of $\delta$ and $\eta$ bound the total error by $\tau n$.
Section~\ref{sec:additive-proof} gives the algorithm and its analysis.

Bonamy and co-authors~\cite{bonamy2018,bonamy2021} studied Maximum
Independent Set on graphs of bounded VC dimension,
linear independence number, and bounded induced odd
cycle packing number. They defined $\mathcal X(d,\beta,i)$
as the class of graphs $H$ whose neighborhood VC dimension
satisfies $\VC(H)\leq d$, whose independence number satisfies
$\alpha(H)\geq\beta|V(H)|$, and whose induced odd cycle
packing number satisfies $\iocp(H)\leq i$.
They obtained a randomized EPTAS and a deterministic PTAS
for Maximum Independent Set on this class. In our second
result, we improve their result and obtain a 
deterministic EPTAS.  We prove the following using 
Theorem~\ref{thm:additive}.

\begin{theorem}\label{thm:x-eptas}
For fixed integers $d,i\geq0$ and a constant $0<\beta\leq1$,
given an $n$-vertex graph $H\in\mathcal X(d,\beta,i)$ and $0<\epsilon<1$,
one can deterministically find an independent set of size at least
$(1-\epsilon)\alpha(H)$ in time
\begin{linenomath}
$$
2^{O_{d,\beta,i}(\epsilon^{-3}\log(2/\epsilon))}n^{O(1)}.
$$
\end{linenomath}
For $i=0$, a maximum independent set can be found in polynomial time.
\end{theorem}

We next apply Theorem~\ref{thm:x-eptas} to Maximum Clique on geometric
graph classes. The reduction uses complements of induced subgraphs of
the form $J[N_J[v]]$, where $J$ is an induced subgraph of the input graph.
Our third result answers the derandomization question for disk graphs
and three-dimensional unit-ball graphs.

\begin{theorem}\label{thm:clique}
Let $G$ be an $n$-vertex disk graph or three-dimensional unit-ball graph.
Given $G$ and $0<\epsilon<1$, one can deterministically
find a clique of size at least $(1-\epsilon)\omega(G)$ in time
\begin{linenomath}
$$
2^{O(\epsilon^{-3}\log(2/\epsilon))}n^{O(1)}.
$$
\end{linenomath}
No geometric representation is required.
\end{theorem}

To prove Theorem~\ref{thm:clique}, we show that for both
graph classes, a vertex $a$ satisfying
$|N_G[a]|\leq c\,\omega(G[N_G[a]])$, for some constant $c$,
can be found in polynomial time. We take the complement
of $G[N_G[a]]$ and apply Theorem~\ref{thm:x-eptas} to
obtain a $(1-\epsilon)$-approximation of a maximum clique
of $G[N_G[a]]$. We then delete $a$ from $G$ and repeat
the procedure until the graph becomes empty. Finally,
we return a largest clique among all the cliques obtained
during this procedure. This guarantees a deterministic
EPTAS for both graph classes.

The main step in obtaining the deterministic EPTAS of
Theorem~\ref{thm:clique} is the deterministic additive
approximation given in Theorem~\ref{thm:additive}.
The main difficulty in derandomizing the randomized EPTAS
of~\cite{bonamy2018,bonamy2021} is to find a suitable sample
contained in an unknown maximum or near-maximum independent
set. Enumerating all possible samples gives a deterministic
PTAS, but the exponent of its polynomial running time
depends on the approximation error. While their algorithm
uses the $\epsilon$-net theorem of Haussler and
Welzl~\cite{haussler1987}, our algorithm in
Theorem~\ref{thm:additive} uses Haussler's packing
theorem~\cite{haussler1995} to compute a small set of
representatives for vertices of large degree.
Our main observation is that selecting a representative
of a vertex of a maximum independent set causes only
a small additive loss, even if the representative does
not belong to that independent set. This allows us to
bound both the branching factor and the recursion depth
independently of the number of vertices.
We then use the deterministic large-odd-girth algorithm
of Dvo\v{r}\'ak and Pek\'arek~\cite{dvorak2023} to handle
the remaining graphs with small neighborhoods.

Our fourth result is on Grelier's class $\Pi^3$~\cite{grelier2022}. We first define this graph class. 
Let $\mathcal U$ be the closed ball of radius one centered at the origin in $\mathbb R^3$, and let $D$ be a closed disk in the plane $z=0$. The \emph{3-pancake} defined by $D$ is its Minkowski sum with $\mathcal U$,
\begin{linenomath}
$$
D+\mathcal U=\{x+y:x\in D,\ y\in\mathcal U\}.
$$
\end{linenomath}
Equivalently, it is the set of points at distance at most one from $D$. Figure~\ref{fig:pancake} illustrates a 3-pancake. It has thickness two, and its intersection with $z=0$ is a disk with the same center as $D$ and radius one larger than that of $D$. The class $\Pi^3$ consists of intersection graphs of indexed finite families of 3-pancakes and unit balls. All disks defining the pancakes lie in the same plane, while the unit-ball centers may lie anywhere in $\mathbb R^3$. Repeated objects are allowed. Grelier showed that $\Pi^3$ contains both disk graphs and three-dimensional unit-ball graphs~\cite{grelier2022}.

\begin{figure}[htbp]
  \centering
  \subcaptionbox{A 3-pancake $D+\mathcal{U}$.\label{fig:pancake:3d}}[0.52\textwidth][c]{%
    \begin{tikzpicture}[scale=0.62,>=Latex,every node/.style={font=\footnotesize}]
      \draw[black!70] (0.00,-0.94) -- (0.00,-2.44);
      \fill[pancake!55] (-2.60,-0.00) -- (-2.60,-0.03) -- (-2.59,-0.15) -- (-2.59,-0.18) -- (-2.56,-0.30) -- (-2.55,-0.33) -- (-2.54,-0.37) -- (-2.50,-0.48) -- (-2.49,-0.51) -- (-2.43,-0.62) -- (-2.41,-0.65) -- (-2.39,-0.67) -- (-2.32,-0.77) -- (-2.30,-0.80) -- (-2.28,-0.82) -- (-2.19,-0.91) -- (-2.17,-0.93) -- (-2.14,-0.96) -- (-2.11,-0.99) -- (-2.02,-1.05) -- (-1.99,-1.08) -- (-1.95,-1.10) -- (-1.91,-1.12) -- (-1.87,-1.15) -- (-1.78,-1.19) -- (-1.74,-1.22) -- (-1.70,-1.24) -- (-1.65,-1.26) -- (-1.61,-1.28) -- (-1.56,-1.29) -- (-1.51,-1.31) -- (-1.46,-1.33) -- (-1.41,-1.35) -- (-1.33,-1.37) -- (-1.27,-1.39) -- (-1.22,-1.40) -- (-1.17,-1.42) -- (-1.11,-1.43) -- (-1.05,-1.44) -- (-0.99,-1.46) -- (-0.93,-1.47) -- (-0.87,-1.48) -- (-0.81,-1.49) -- (-0.74,-1.50) -- (-0.68,-1.51) -- (-0.61,-1.51) -- (-0.55,-1.52) -- (-0.48,-1.53) -- (-0.41,-1.53) -- (-0.34,-1.54) -- (-0.28,-1.54) -- (-0.21,-1.54) -- (-0.14,-1.54) -- (-0.07,-1.55) -- (0.00,-1.55) -- (0.07,-1.55) -- (0.14,-1.54) -- (0.21,-1.54) -- (0.28,-1.54) -- (0.34,-1.54) -- (0.41,-1.53) -- (0.48,-1.53) -- (0.55,-1.52) -- (0.61,-1.51) -- (0.68,-1.51) -- (0.74,-1.50) -- (0.81,-1.49) -- (0.87,-1.48) -- (0.93,-1.47) -- (0.99,-1.46) -- (1.05,-1.44) -- (1.11,-1.43) -- (1.17,-1.42) -- (1.22,-1.40) -- (1.27,-1.39) -- (1.33,-1.37) -- (1.41,-1.35) -- (1.46,-1.33) -- (1.51,-1.31) -- (1.56,-1.29) -- (1.61,-1.28) -- (1.65,-1.26) -- (1.70,-1.24) -- (1.74,-1.22) -- (1.78,-1.19) -- (1.87,-1.15) -- (1.91,-1.12) -- (1.95,-1.10) -- (1.99,-1.08) -- (2.02,-1.05) -- (2.11,-0.99) -- (2.14,-0.96) -- (2.17,-0.93) -- (2.19,-0.91) -- (2.28,-0.82) -- (2.30,-0.80) -- (2.32,-0.77) -- (2.39,-0.67) -- (2.41,-0.65) -- (2.43,-0.62) -- (2.49,-0.51) -- (2.50,-0.48) -- (2.54,-0.37) -- (2.55,-0.33) -- (2.56,-0.30) -- (2.59,-0.18) -- (2.59,-0.15) -- (2.60,-0.03) -- (2.60,0.00) -- (2.60,0.03) -- (2.59,0.06) -- (2.59,0.09) -- (2.57,0.12) -- (2.56,0.15) -- (2.54,0.18) -- (2.52,0.22) -- (2.50,0.25) -- (2.47,0.27) -- (2.44,0.30) -- (2.41,0.33) -- (2.38,0.36) -- (2.34,0.39) -- (2.30,0.42) -- (2.25,0.44) -- (2.20,0.47) -- (2.16,0.50) -- (2.10,0.52) -- (2.05,0.55) -- (1.99,0.57) -- (1.93,0.59) -- (1.87,0.62) -- (1.81,0.64) -- (1.74,0.66) -- (1.67,0.68) -- (1.60,0.70) -- (1.53,0.72) -- (1.45,0.74) -- (1.38,0.75) -- (1.30,0.77) -- (1.22,0.79) -- (1.14,0.80) -- (1.06,0.81) -- (0.97,0.82) -- (0.89,0.84) -- (0.80,0.85) -- (0.72,0.85) -- (0.63,0.86) -- (0.54,0.87) -- (0.45,0.88) -- (0.36,0.88) -- (0.27,0.88) -- (0.18,0.89) -- (0.09,0.89) -- (-0.00,0.89) -- (-0.09,0.89) -- (-0.18,0.89) -- (-0.27,0.88) -- (-0.36,0.88) -- (-0.45,0.88) -- (-0.54,0.87) -- (-0.63,0.86) -- (-0.72,0.85) -- (-0.80,0.85) -- (-0.89,0.84) -- (-0.97,0.82) -- (-1.06,0.81) -- (-1.14,0.80) -- (-1.22,0.79) -- (-1.30,0.77) -- (-1.38,0.75) -- (-1.45,0.74) -- (-1.53,0.72) -- (-1.60,0.70) -- (-1.67,0.68) -- (-1.74,0.66) -- (-1.81,0.64) -- (-1.87,0.62) -- (-1.93,0.59) -- (-1.99,0.57) -- (-2.05,0.55) -- (-2.10,0.52) -- (-2.16,0.50) -- (-2.20,0.47) -- (-2.25,0.44) -- (-2.30,0.42) -- (-2.34,0.39) -- (-2.38,0.36) -- (-2.41,0.33) -- (-2.44,0.30) -- (-2.47,0.27) -- (-2.50,0.25) -- (-2.52,0.22) -- (-2.54,0.18) -- (-2.56,0.15) -- (-2.57,0.12) -- (-2.59,0.09) -- (-2.59,0.06) -- (-2.60,0.03) -- cycle;
      \draw[pancake!90!black,thick] (-2.60,-0.00) -- (-2.60,-0.03) -- (-2.59,-0.15) -- (-2.59,-0.18) -- (-2.56,-0.30) -- (-2.55,-0.33) -- (-2.54,-0.37) -- (-2.50,-0.48) -- (-2.49,-0.51) -- (-2.43,-0.62) -- (-2.41,-0.65) -- (-2.39,-0.67) -- (-2.32,-0.77) -- (-2.30,-0.80) -- (-2.28,-0.82) -- (-2.19,-0.91) -- (-2.17,-0.93) -- (-2.14,-0.96) -- (-2.11,-0.99) -- (-2.02,-1.05) -- (-1.99,-1.08) -- (-1.95,-1.10) -- (-1.91,-1.12) -- (-1.87,-1.15) -- (-1.78,-1.19) -- (-1.74,-1.22) -- (-1.70,-1.24) -- (-1.65,-1.26) -- (-1.61,-1.28) -- (-1.56,-1.29) -- (-1.51,-1.31) -- (-1.46,-1.33) -- (-1.41,-1.35) -- (-1.33,-1.37) -- (-1.27,-1.39) -- (-1.22,-1.40) -- (-1.17,-1.42) -- (-1.11,-1.43) -- (-1.05,-1.44) -- (-0.99,-1.46) -- (-0.93,-1.47) -- (-0.87,-1.48) -- (-0.81,-1.49) -- (-0.74,-1.50) -- (-0.68,-1.51) -- (-0.61,-1.51) -- (-0.55,-1.52) -- (-0.48,-1.53) -- (-0.41,-1.53) -- (-0.34,-1.54) -- (-0.28,-1.54) -- (-0.21,-1.54) -- (-0.14,-1.54) -- (-0.07,-1.55) -- (0.00,-1.55) -- (0.07,-1.55) -- (0.14,-1.54) -- (0.21,-1.54) -- (0.28,-1.54) -- (0.34,-1.54) -- (0.41,-1.53) -- (0.48,-1.53) -- (0.55,-1.52) -- (0.61,-1.51) -- (0.68,-1.51) -- (0.74,-1.50) -- (0.81,-1.49) -- (0.87,-1.48) -- (0.93,-1.47) -- (0.99,-1.46) -- (1.05,-1.44) -- (1.11,-1.43) -- (1.17,-1.42) -- (1.22,-1.40) -- (1.27,-1.39) -- (1.33,-1.37) -- (1.41,-1.35) -- (1.46,-1.33) -- (1.51,-1.31) -- (1.56,-1.29) -- (1.61,-1.28) -- (1.65,-1.26) -- (1.70,-1.24) -- (1.74,-1.22) -- (1.78,-1.19) -- (1.87,-1.15) -- (1.91,-1.12) -- (1.95,-1.10) -- (1.99,-1.08) -- (2.02,-1.05) -- (2.11,-0.99) -- (2.14,-0.96) -- (2.17,-0.93) -- (2.19,-0.91) -- (2.28,-0.82) -- (2.30,-0.80) -- (2.32,-0.77) -- (2.39,-0.67) -- (2.41,-0.65) -- (2.43,-0.62) -- (2.49,-0.51) -- (2.50,-0.48) -- (2.54,-0.37) -- (2.55,-0.33) -- (2.56,-0.30) -- (2.59,-0.18) -- (2.59,-0.15) -- (2.60,-0.03) -- (2.60,0.00) -- (2.60,0.03) -- (2.59,0.06) -- (2.59,0.09) -- (2.57,0.12) -- (2.56,0.15) -- (2.54,0.18) -- (2.52,0.22) -- (2.50,0.25) -- (2.47,0.27) -- (2.44,0.30) -- (2.41,0.33) -- (2.38,0.36) -- (2.34,0.39) -- (2.30,0.42) -- (2.25,0.44) -- (2.20,0.47) -- (2.16,0.50) -- (2.10,0.52) -- (2.05,0.55) -- (1.99,0.57) -- (1.93,0.59) -- (1.87,0.62) -- (1.81,0.64) -- (1.74,0.66) -- (1.67,0.68) -- (1.60,0.70) -- (1.53,0.72) -- (1.45,0.74) -- (1.38,0.75) -- (1.30,0.77) -- (1.22,0.79) -- (1.14,0.80) -- (1.06,0.81) -- (0.97,0.82) -- (0.89,0.84) -- (0.80,0.85) -- (0.72,0.85) -- (0.63,0.86) -- (0.54,0.87) -- (0.45,0.88) -- (0.36,0.88) -- (0.27,0.88) -- (0.18,0.89) -- (0.09,0.89) -- (-0.00,0.89) -- (-0.09,0.89) -- (-0.18,0.89) -- (-0.27,0.88) -- (-0.36,0.88) -- (-0.45,0.88) -- (-0.54,0.87) -- (-0.63,0.86) -- (-0.72,0.85) -- (-0.80,0.85) -- (-0.89,0.84) -- (-0.97,0.82) -- (-1.06,0.81) -- (-1.14,0.80) -- (-1.22,0.79) -- (-1.30,0.77) -- (-1.38,0.75) -- (-1.45,0.74) -- (-1.53,0.72) -- (-1.60,0.70) -- (-1.67,0.68) -- (-1.74,0.66) -- (-1.81,0.64) -- (-1.87,0.62) -- (-1.93,0.59) -- (-1.99,0.57) -- (-2.05,0.55) -- (-2.10,0.52) -- (-2.16,0.50) -- (-2.20,0.47) -- (-2.25,0.44) -- (-2.30,0.42) -- (-2.34,0.39) -- (-2.38,0.36) -- (-2.41,0.33) -- (-2.44,0.30) -- (-2.47,0.27) -- (-2.50,0.25) -- (-2.52,0.22) -- (-2.54,0.18) -- (-2.56,0.15) -- (-2.57,0.12) -- (-2.59,0.09) -- (-2.59,0.06) -- (-2.60,0.03) -- cycle;
      \fill[black!8,fill opacity=0.75] (1.21,-1.54) -- (4.51,0.41) -- (-1.21,1.54) -- (-4.51,-0.41) -- cycle;
      \draw[black!35] (1.21,-1.54) -- (4.51,0.41) -- (-1.21,1.54) -- (-4.51,-0.41) -- cycle;
      \fill[pancake!40] (-2.60,-0.00) -- (-2.60,-0.03) -- (-2.59,-0.06) -- (-2.59,-0.09) -- (-2.57,-0.12) -- (-2.56,-0.15) -- (-2.54,-0.18) -- (-2.52,-0.22) -- (-2.50,-0.25) -- (-2.47,-0.27) -- (-2.44,-0.30) -- (-2.41,-0.33) -- (-2.38,-0.36) -- (-2.34,-0.39) -- (-2.30,-0.42) -- (-2.25,-0.44) -- (-2.20,-0.47) -- (-2.16,-0.50) -- (-2.10,-0.52) -- (-2.05,-0.55) -- (-1.99,-0.57) -- (-1.93,-0.59) -- (-1.87,-0.62) -- (-1.81,-0.64) -- (-1.74,-0.66) -- (-1.67,-0.68) -- (-1.60,-0.70) -- (-1.53,-0.72) -- (-1.45,-0.74) -- (-1.38,-0.75) -- (-1.30,-0.77) -- (-1.22,-0.79) -- (-1.14,-0.80) -- (-1.06,-0.81) -- (-0.97,-0.82) -- (-0.89,-0.84) -- (-0.80,-0.85) -- (-0.72,-0.85) -- (-0.63,-0.86) -- (-0.54,-0.87) -- (-0.45,-0.88) -- (-0.36,-0.88) -- (-0.27,-0.88) -- (-0.18,-0.89) -- (-0.09,-0.89) -- (0.00,-0.89) -- (0.09,-0.89) -- (0.18,-0.89) -- (0.27,-0.88) -- (0.36,-0.88) -- (0.45,-0.88) -- (0.54,-0.87) -- (0.63,-0.86) -- (0.72,-0.85) -- (0.80,-0.85) -- (0.89,-0.84) -- (0.97,-0.82) -- (1.06,-0.81) -- (1.14,-0.80) -- (1.22,-0.79) -- (1.30,-0.77) -- (1.38,-0.75) -- (1.45,-0.74) -- (1.53,-0.72) -- (1.60,-0.70) -- (1.67,-0.68) -- (1.74,-0.66) -- (1.81,-0.64) -- (1.87,-0.62) -- (1.93,-0.59) -- (1.99,-0.57) -- (2.05,-0.55) -- (2.10,-0.52) -- (2.16,-0.50) -- (2.20,-0.47) -- (2.25,-0.44) -- (2.30,-0.42) -- (2.34,-0.39) -- (2.38,-0.36) -- (2.41,-0.33) -- (2.44,-0.30) -- (2.47,-0.27) -- (2.50,-0.25) -- (2.52,-0.22) -- (2.54,-0.18) -- (2.56,-0.15) -- (2.57,-0.12) -- (2.59,-0.09) -- (2.59,-0.06) -- (2.60,-0.03) -- (2.60,0.00) -- (2.60,0.03) -- (2.59,0.15) -- (2.59,0.18) -- (2.56,0.30) -- (2.55,0.33) -- (2.54,0.37) -- (2.50,0.48) -- (2.49,0.51) -- (2.43,0.62) -- (2.41,0.65) -- (2.39,0.67) -- (2.32,0.77) -- (2.30,0.80) -- (2.28,0.82) -- (2.19,0.91) -- (2.17,0.93) -- (2.14,0.96) -- (2.11,0.99) -- (2.02,1.05) -- (1.99,1.08) -- (1.95,1.10) -- (1.91,1.12) -- (1.87,1.15) -- (1.78,1.19) -- (1.74,1.22) -- (1.70,1.24) -- (1.65,1.26) -- (1.61,1.28) -- (1.56,1.29) -- (1.51,1.31) -- (1.46,1.33) -- (1.41,1.35) -- (1.33,1.37) -- (1.27,1.39) -- (1.22,1.40) -- (1.17,1.42) -- (1.11,1.43) -- (1.05,1.44) -- (0.99,1.46) -- (0.93,1.47) -- (0.87,1.48) -- (0.81,1.49) -- (0.74,1.50) -- (0.68,1.51) -- (0.61,1.51) -- (0.55,1.52) -- (0.48,1.53) -- (0.41,1.53) -- (0.34,1.54) -- (0.28,1.54) -- (0.21,1.54) -- (0.14,1.54) -- (0.07,1.55) -- (-0.00,1.55) -- (-0.07,1.55) -- (-0.14,1.54) -- (-0.21,1.54) -- (-0.28,1.54) -- (-0.34,1.54) -- (-0.41,1.53) -- (-0.48,1.53) -- (-0.55,1.52) -- (-0.61,1.51) -- (-0.68,1.51) -- (-0.74,1.50) -- (-0.81,1.49) -- (-0.87,1.48) -- (-0.93,1.47) -- (-0.99,1.46) -- (-1.05,1.44) -- (-1.11,1.43) -- (-1.17,1.42) -- (-1.22,1.40) -- (-1.27,1.39) -- (-1.33,1.37) -- (-1.41,1.35) -- (-1.46,1.33) -- (-1.51,1.31) -- (-1.56,1.29) -- (-1.61,1.28) -- (-1.65,1.26) -- (-1.70,1.24) -- (-1.74,1.22) -- (-1.78,1.19) -- (-1.87,1.15) -- (-1.91,1.12) -- (-1.95,1.10) -- (-1.99,1.08) -- (-2.02,1.05) -- (-2.11,0.99) -- (-2.14,0.96) -- (-2.17,0.93) -- (-2.19,0.91) -- (-2.28,0.82) -- (-2.30,0.80) -- (-2.32,0.77) -- (-2.39,0.67) -- (-2.41,0.65) -- (-2.43,0.62) -- (-2.49,0.51) -- (-2.50,0.48) -- (-2.54,0.37) -- (-2.55,0.33) -- (-2.56,0.30) -- (-2.59,0.18) -- (-2.59,0.15) -- (-2.60,0.03) -- cycle;
      \fill[pancake!18] (-0.80,0.47) -- (-0.71,0.45) -- (-0.61,0.43) -- (-0.51,0.42) -- (-0.41,0.41) -- (-0.31,0.40) -- (-0.21,0.40) -- (-0.10,0.39) -- (0.00,0.39) -- (0.10,0.39) -- (0.21,0.40) -- (0.31,0.40) -- (0.41,0.41) -- (0.51,0.42) -- (0.61,0.43) -- (0.71,0.45) -- (0.80,0.47) -- (0.89,0.48) -- (0.97,0.51) -- (1.05,0.53) -- (1.13,0.55) -- (1.20,0.58) -- (1.27,0.61) -- (1.33,0.64) -- (1.39,0.67) -- (1.43,0.70) -- (1.48,0.73) -- (1.52,0.76) -- (1.55,0.80) -- (1.57,0.83) -- (1.59,0.87) -- (1.60,0.90) -- (1.60,0.94) -- (1.60,0.98) -- (1.59,1.01) -- (1.57,1.05) -- (1.55,1.08) -- (1.52,1.12) -- (1.48,1.15) -- (1.43,1.18) -- (1.39,1.21) -- (1.33,1.24) -- (1.27,1.27) -- (1.20,1.30) -- (1.13,1.33) -- (1.05,1.35) -- (0.97,1.37) -- (0.89,1.39) -- (0.80,1.41) -- (0.71,1.43) -- (0.61,1.45) -- (0.51,1.46) -- (0.41,1.47) -- (0.31,1.48) -- (0.21,1.48) -- (0.10,1.49) -- (0.00,1.49) -- (-0.10,1.49) -- (-0.21,1.48) -- (-0.31,1.48) -- (-0.41,1.47) -- (-0.51,1.46) -- (-0.61,1.45) -- (-0.71,1.43) -- (-0.80,1.41) -- (-0.89,1.39) -- (-0.97,1.37) -- (-1.05,1.35) -- (-1.13,1.33) -- (-1.20,1.30) -- (-1.27,1.27) -- (-1.33,1.24) -- (-1.39,1.21) -- (-1.43,1.18) -- (-1.48,1.15) -- (-1.52,1.12) -- (-1.55,1.08) -- (-1.57,1.05) -- (-1.59,1.01) -- (-1.60,0.98) -- (-1.60,0.94) -- (-1.60,0.90) -- (-1.59,0.87) -- (-1.57,0.83) -- (-1.55,0.80) -- (-1.52,0.76) -- (-1.48,0.73) -- (-1.43,0.70) -- (-1.39,0.67) -- (-1.33,0.64) -- (-1.27,0.61) -- (-1.20,0.58) -- (-1.13,0.55) -- (-1.05,0.53) -- (-0.97,0.51) -- (-0.89,0.48) -- (-0.80,0.47) -- cycle;
      \draw[pancake!60!black!70,thin] (-0.80,0.47) -- (-0.71,0.45) -- (-0.61,0.43) -- (-0.51,0.42) -- (-0.41,0.41) -- (-0.31,0.40) -- (-0.21,0.40) -- (-0.10,0.39) -- (0.00,0.39) -- (0.10,0.39) -- (0.21,0.40) -- (0.31,0.40) -- (0.41,0.41) -- (0.51,0.42) -- (0.61,0.43) -- (0.71,0.45) -- (0.80,0.47) -- (0.89,0.48) -- (0.97,0.51) -- (1.05,0.53) -- (1.13,0.55) -- (1.20,0.58) -- (1.27,0.61) -- (1.33,0.64) -- (1.39,0.67) -- (1.43,0.70) -- (1.48,0.73) -- (1.52,0.76) -- (1.55,0.80) -- (1.57,0.83) -- (1.59,0.87) -- (1.60,0.90) -- (1.60,0.94) -- (1.60,0.98) -- (1.59,1.01) -- (1.57,1.05) -- (1.55,1.08) -- (1.52,1.12) -- (1.48,1.15) -- (1.43,1.18) -- (1.39,1.21) -- (1.33,1.24) -- (1.27,1.27) -- (1.20,1.30) -- (1.13,1.33) -- (1.05,1.35) -- (0.97,1.37) -- (0.89,1.39) -- (0.80,1.41) -- (0.71,1.43) -- (0.61,1.45) -- (0.51,1.46) -- (0.41,1.47) -- (0.31,1.48) -- (0.21,1.48) -- (0.10,1.49) -- (0.00,1.49) -- (-0.10,1.49) -- (-0.21,1.48) -- (-0.31,1.48) -- (-0.41,1.47) -- (-0.51,1.46) -- (-0.61,1.45) -- (-0.71,1.43) -- (-0.80,1.41) -- (-0.89,1.39) -- (-0.97,1.37) -- (-1.05,1.35) -- (-1.13,1.33) -- (-1.20,1.30) -- (-1.27,1.27) -- (-1.33,1.24) -- (-1.39,1.21) -- (-1.43,1.18) -- (-1.48,1.15) -- (-1.52,1.12) -- (-1.55,1.08) -- (-1.57,1.05) -- (-1.59,1.01) -- (-1.60,0.98) -- (-1.60,0.94) -- (-1.60,0.90) -- (-1.59,0.87) -- (-1.57,0.83) -- (-1.55,0.80) -- (-1.52,0.76) -- (-1.48,0.73) -- (-1.43,0.70) -- (-1.39,0.67) -- (-1.33,0.64) -- (-1.27,0.61) -- (-1.20,0.58) -- (-1.13,0.55) -- (-1.05,0.53) -- (-0.97,0.51) -- (-0.89,0.48) -- (-0.80,0.47) -- cycle;
      \draw[pancake!90!black,thick] (-2.60,-0.00) -- (-2.60,-0.03) -- (-2.59,-0.06) -- (-2.59,-0.09) -- (-2.57,-0.12) -- (-2.56,-0.15) -- (-2.54,-0.18) -- (-2.52,-0.22) -- (-2.50,-0.25) -- (-2.47,-0.27) -- (-2.44,-0.30) -- (-2.41,-0.33) -- (-2.38,-0.36) -- (-2.34,-0.39) -- (-2.30,-0.42) -- (-2.25,-0.44) -- (-2.20,-0.47) -- (-2.16,-0.50) -- (-2.10,-0.52) -- (-2.05,-0.55) -- (-1.99,-0.57) -- (-1.93,-0.59) -- (-1.87,-0.62) -- (-1.81,-0.64) -- (-1.74,-0.66) -- (-1.67,-0.68) -- (-1.60,-0.70) -- (-1.53,-0.72) -- (-1.45,-0.74) -- (-1.38,-0.75) -- (-1.30,-0.77) -- (-1.22,-0.79) -- (-1.14,-0.80) -- (-1.06,-0.81) -- (-0.97,-0.82) -- (-0.89,-0.84) -- (-0.80,-0.85) -- (-0.72,-0.85) -- (-0.63,-0.86) -- (-0.54,-0.87) -- (-0.45,-0.88) -- (-0.36,-0.88) -- (-0.27,-0.88) -- (-0.18,-0.89) -- (-0.09,-0.89) -- (0.00,-0.89) -- (0.09,-0.89) -- (0.18,-0.89) -- (0.27,-0.88) -- (0.36,-0.88) -- (0.45,-0.88) -- (0.54,-0.87) -- (0.63,-0.86) -- (0.72,-0.85) -- (0.80,-0.85) -- (0.89,-0.84) -- (0.97,-0.82) -- (1.06,-0.81) -- (1.14,-0.80) -- (1.22,-0.79) -- (1.30,-0.77) -- (1.38,-0.75) -- (1.45,-0.74) -- (1.53,-0.72) -- (1.60,-0.70) -- (1.67,-0.68) -- (1.74,-0.66) -- (1.81,-0.64) -- (1.87,-0.62) -- (1.93,-0.59) -- (1.99,-0.57) -- (2.05,-0.55) -- (2.10,-0.52) -- (2.16,-0.50) -- (2.20,-0.47) -- (2.25,-0.44) -- (2.30,-0.42) -- (2.34,-0.39) -- (2.38,-0.36) -- (2.41,-0.33) -- (2.44,-0.30) -- (2.47,-0.27) -- (2.50,-0.25) -- (2.52,-0.22) -- (2.54,-0.18) -- (2.56,-0.15) -- (2.57,-0.12) -- (2.59,-0.09) -- (2.59,-0.06) -- (2.60,-0.03) -- (2.60,0.00) -- (2.60,0.03) -- (2.59,0.15) -- (2.59,0.18) -- (2.56,0.30) -- (2.55,0.33) -- (2.54,0.37) -- (2.50,0.48) -- (2.49,0.51) -- (2.43,0.62) -- (2.41,0.65) -- (2.39,0.67) -- (2.32,0.77) -- (2.30,0.80) -- (2.28,0.82) -- (2.19,0.91) -- (2.17,0.93) -- (2.14,0.96) -- (2.11,0.99) -- (2.02,1.05) -- (1.99,1.08) -- (1.95,1.10) -- (1.91,1.12) -- (1.87,1.15) -- (1.78,1.19) -- (1.74,1.22) -- (1.70,1.24) -- (1.65,1.26) -- (1.61,1.28) -- (1.56,1.29) -- (1.51,1.31) -- (1.46,1.33) -- (1.41,1.35) -- (1.33,1.37) -- (1.27,1.39) -- (1.22,1.40) -- (1.17,1.42) -- (1.11,1.43) -- (1.05,1.44) -- (0.99,1.46) -- (0.93,1.47) -- (0.87,1.48) -- (0.81,1.49) -- (0.74,1.50) -- (0.68,1.51) -- (0.61,1.51) -- (0.55,1.52) -- (0.48,1.53) -- (0.41,1.53) -- (0.34,1.54) -- (0.28,1.54) -- (0.21,1.54) -- (0.14,1.54) -- (0.07,1.55) -- (-0.00,1.55) -- (-0.07,1.55) -- (-0.14,1.54) -- (-0.21,1.54) -- (-0.28,1.54) -- (-0.34,1.54) -- (-0.41,1.53) -- (-0.48,1.53) -- (-0.55,1.52) -- (-0.61,1.51) -- (-0.68,1.51) -- (-0.74,1.50) -- (-0.81,1.49) -- (-0.87,1.48) -- (-0.93,1.47) -- (-0.99,1.46) -- (-1.05,1.44) -- (-1.11,1.43) -- (-1.17,1.42) -- (-1.22,1.40) -- (-1.27,1.39) -- (-1.33,1.37) -- (-1.41,1.35) -- (-1.46,1.33) -- (-1.51,1.31) -- (-1.56,1.29) -- (-1.61,1.28) -- (-1.65,1.26) -- (-1.70,1.24) -- (-1.74,1.22) -- (-1.78,1.19) -- (-1.87,1.15) -- (-1.91,1.12) -- (-1.95,1.10) -- (-1.99,1.08) -- (-2.02,1.05) -- (-2.11,0.99) -- (-2.14,0.96) -- (-2.17,0.93) -- (-2.19,0.91) -- (-2.28,0.82) -- (-2.30,0.80) -- (-2.32,0.77) -- (-2.39,0.67) -- (-2.41,0.65) -- (-2.43,0.62) -- (-2.49,0.51) -- (-2.50,0.48) -- (-2.54,0.37) -- (-2.55,0.33) -- (-2.56,0.30) -- (-2.59,0.18) -- (-2.59,0.15) -- (-2.60,0.03) -- cycle;
      \draw[pancake!90!black] (-2.60,-0.00) -- (-2.60,-0.02) -- (-2.60,-0.05) -- (-2.59,-0.07) -- (-2.59,-0.09) -- (-2.58,-0.12) -- (-2.57,-0.14) -- (-2.56,-0.16) -- (-2.54,-0.18) -- (-2.53,-0.21) -- (-2.51,-0.23) -- (-2.49,-0.25) -- (-2.47,-0.27) -- (-2.45,-0.30) -- (-2.43,-0.32) -- (-2.40,-0.34) -- (-2.38,-0.36) -- (-2.35,-0.38) -- (-2.32,-0.40) -- (-2.28,-0.42) -- (-2.25,-0.44) -- (-2.22,-0.46) -- (-2.18,-0.48) -- (-2.14,-0.50) -- (-2.10,-0.52) -- (-2.06,-0.54) -- (-2.02,-0.56) -- (-1.98,-0.58) -- (-1.93,-0.60) -- (-1.89,-0.61) -- (-1.84,-0.63) -- (-1.79,-0.65) -- (-1.74,-0.66) -- (-1.69,-0.68) -- (-1.64,-0.69) -- (-1.58,-0.71) -- (-1.53,-0.72) -- (-1.47,-0.73) -- (-1.42,-0.75) -- (-1.36,-0.76) -- (-1.30,-0.77) -- (-1.24,-0.78) -- (-1.18,-0.79) -- (-1.12,-0.80) -- (-1.06,-0.81) -- (-0.99,-0.82) -- (-0.93,-0.83) -- (-0.87,-0.84) -- (-0.80,-0.85) -- (-0.74,-0.85) -- (-0.67,-0.86) -- (-0.61,-0.86) -- (-0.54,-0.87) -- (-0.47,-0.87) -- (-0.41,-0.88) -- (-0.34,-0.88) -- (-0.27,-0.88) -- (-0.20,-0.89) -- (-0.14,-0.89) -- (-0.07,-0.89) -- (0.00,-0.89) -- (0.07,-0.89) -- (0.14,-0.89) -- (0.20,-0.89) -- (0.27,-0.88) -- (0.34,-0.88) -- (0.41,-0.88) -- (0.47,-0.87) -- (0.54,-0.87) -- (0.61,-0.86) -- (0.67,-0.86) -- (0.74,-0.85) -- (0.80,-0.85) -- (0.87,-0.84) -- (0.93,-0.83) -- (0.99,-0.82) -- (1.06,-0.81) -- (1.12,-0.80) -- (1.18,-0.79) -- (1.24,-0.78) -- (1.30,-0.77) -- (1.36,-0.76) -- (1.42,-0.75) -- (1.47,-0.73) -- (1.53,-0.72) -- (1.58,-0.71) -- (1.64,-0.69) -- (1.69,-0.68) -- (1.74,-0.66) -- (1.79,-0.65) -- (1.84,-0.63) -- (1.89,-0.61) -- (1.93,-0.60) -- (1.98,-0.58) -- (2.02,-0.56) -- (2.06,-0.54) -- (2.10,-0.52) -- (2.14,-0.50) -- (2.18,-0.48) -- (2.22,-0.46) -- (2.25,-0.44) -- (2.28,-0.42) -- (2.32,-0.40) -- (2.35,-0.38) -- (2.38,-0.36) -- (2.40,-0.34) -- (2.43,-0.32) -- (2.45,-0.30) -- (2.47,-0.27) -- (2.49,-0.25) -- (2.51,-0.23) -- (2.53,-0.21) -- (2.54,-0.18) -- (2.56,-0.16) -- (2.57,-0.14) -- (2.58,-0.12) -- (2.59,-0.09) -- (2.59,-0.07) -- (2.60,-0.05) -- (2.60,-0.02);
      \draw[red!75!black,densely dashed,thick] (-0.80,-0.47) -- (-0.71,-0.49) -- (-0.61,-0.51) -- (-0.51,-0.52) -- (-0.41,-0.53) -- (-0.31,-0.54) -- (-0.21,-0.54) -- (-0.10,-0.55) -- (0.00,-0.55) -- (0.10,-0.55) -- (0.21,-0.54) -- (0.31,-0.54) -- (0.41,-0.53) -- (0.51,-0.52) -- (0.61,-0.51) -- (0.71,-0.49) -- (0.80,-0.47) -- (0.89,-0.46) -- (0.97,-0.43) -- (1.05,-0.41) -- (1.13,-0.39) -- (1.20,-0.36) -- (1.27,-0.33) -- (1.33,-0.30) -- (1.39,-0.27) -- (1.43,-0.24) -- (1.48,-0.21) -- (1.52,-0.18) -- (1.55,-0.14) -- (1.57,-0.11) -- (1.59,-0.07) -- (1.60,-0.04) -- (1.60,0.00) -- (1.60,0.04) -- (1.59,0.07) -- (1.57,0.11) -- (1.55,0.14) -- (1.52,0.18) -- (1.48,0.21) -- (1.43,0.24) -- (1.39,0.27) -- (1.33,0.30) -- (1.27,0.33) -- (1.20,0.36) -- (1.13,0.39) -- (1.05,0.41) -- (0.97,0.43) -- (0.89,0.46) -- (0.80,0.47) -- (0.71,0.49) -- (0.61,0.51) -- (0.51,0.52) -- (0.41,0.53) -- (0.31,0.54) -- (0.21,0.54) -- (0.10,0.55) -- (0.00,0.55) -- (-0.10,0.55) -- (-0.21,0.54) -- (-0.31,0.54) -- (-0.41,0.53) -- (-0.51,0.52) -- (-0.61,0.51) -- (-0.71,0.49) -- (-0.80,0.47) -- (-0.89,0.46) -- (-0.97,0.43) -- (-1.05,0.41) -- (-1.13,0.39) -- (-1.20,0.36) -- (-1.27,0.33) -- (-1.33,0.30) -- (-1.39,0.27) -- (-1.43,0.24) -- (-1.48,0.21) -- (-1.52,0.18) -- (-1.55,0.14) -- (-1.57,0.11) -- (-1.59,0.07) -- (-1.60,0.04) -- (-1.60,-0.00) -- (-1.60,-0.04) -- (-1.59,-0.07) -- (-1.57,-0.11) -- (-1.55,-0.14) -- (-1.52,-0.18) -- (-1.48,-0.21) -- (-1.43,-0.24) -- (-1.39,-0.27) -- (-1.33,-0.30) -- (-1.27,-0.33) -- (-1.20,-0.36) -- (-1.13,-0.39) -- (-1.05,-0.41) -- (-0.97,-0.43) -- (-0.89,-0.46) -- (-0.80,-0.47) -- cycle;
      \draw[black!60,densely dashed] (0.00,-0.94) -- (0.00,0.94);
      \draw[black!60,densely dashed] (0.00,0.00) -- (-1.30,-0.77);
      \draw[black!60,densely dashed] (0.00,0.00) -- (2.25,-0.44);
      \draw[->,black] (0.00,0.94) -- (0.00,2.73) node[above]{$z$};
      \draw[->,black] (-1.30,-0.77) -- (-2.30,-1.36) node[below left=-2pt]{$x$};
      \draw[->,black] (2.25,-0.44) -- (4.16,-0.82) node[right]{$y$};
      \fill (0.00,0.00) circle (1.2pt);
      \node[red!75!black] at (-0.65,0.13) {$D$};
      \node[black!60] at (-3.63,-0.41) {$z=0$};
      \node at (-3.3,1.35) {$D+\mathcal{U}$};
    \end{tikzpicture}
  }\hfill
  \subcaptionbox{Its cross-section with the plane $y=0$.\label{fig:pancake:section}}[0.46\textwidth][c]{%
    \begin{tikzpicture}[scale=0.62,>=Latex,every node/.style={font=\footnotesize}]
      \def\r{1.6}
      \fill[pancake!35] (-\r,1) -- (\r,1) arc[start angle=90,end angle=-90,radius=1]
            -- (-\r,-1) arc[start angle=270,end angle=90,radius=1] -- cycle;
      \draw[pancake!90!black,thick] (-\r,1) -- (\r,1) arc[start angle=90,end angle=-90,radius=1]
            -- (-\r,-1) arc[start angle=270,end angle=90,radius=1] -- cycle;
      \draw[->] (-3.6,0) -- (3.9,0) node[right]{$x$};
      \draw[->] (0,-1.9) -- (0,2.2) node[above]{$z$};
      \draw[red!75!black,line width=2.2pt] (-\r,0) -- (\r,0);
      \node[red!75!black,below] at (-0.85,-0.02) {$D$};
      \draw[<->] (0,-1.35) -- (\r,-1.35) node[midway,below=-1pt]{$r$};
      \draw[<->] (\r,-1.35) -- (\r+1,-1.35) node[midway,below=-1pt]{$1$};
      \draw[black!50,densely dotted] (\r,0) -- (\r,-1.45);
      \draw[black!50,densely dotted] (\r+1,0) -- (\r+1,-1.45);
      \def\t{0.68}
      \draw[black!60,densely dashed] (-3.2,\t) node[left,black]{$z=t$} -- (3.4,\t);
      \draw[<->,black!80] (0,\t) -- ({\r+sqrt(1-\t*\t)},\t);
      \node[black!80,font=\scriptsize] at (1.35,1.38) {$r+\sqrt{1-t^2}$};
      \draw[<->] (3.15,-1) -- (3.15,1);
      \node at (3.35,-0.55) {$2$};
      \draw[black!40,densely dotted] (\r,1) -- (3.3,1);
      \draw[black!40,densely dotted] (\r,-1) -- (3.3,-1);
    \end{tikzpicture}
  }
  \caption{A 3-pancake whose core $D$ is a closed disk of radius $r$ in the plane $z=0$, centered at the origin. (a) The core $D$ (dashed) lies inside $D+\mathcal{U}$, and the plane $z=0$ cuts $D+\mathcal{U}$ in a disk of radius $r+1$. (b) The core $D$ appears as the segment $[-r,r]$ on the $x$-axis. Every point of $D+\mathcal{U}$ has distance at most one from $D$. Hence $D+\mathcal{U}$ has thickness two, and its intersection with the plane $z=t$, for $t\in[-1,1]$, is a disk of radius $r+\sqrt{1-t^2}$.}
  \label{fig:pancake}
\end{figure}

Grelier conjectured that there is an integer $K$ such that
\begin{linenomath}
$$
\iocp(\overline G)\leq K\qquad\text{for every }G\in\Pi^3.
$$
\end{linenomath}
They proved that this conjecture would imply a randomized EPTAS for
Maximum Clique on $\Pi^3$, even when no geometric representation is
given~\cite{grelier2022}.
The following theorem disproves the conjecture and gives a deterministic
EPTAS for graphs in $\Pi^3$ whose complements have bounded induced odd cycle packing number.

\begin{theorem}\label{thm:pi3}
The following statements hold for Grelier's class $\Pi^3$.
\begin{enumerate}
\item\label{item:pi3-counterexample}
For every integer $N\geq1$, the complete $N$-partite graph $G_N$
with three vertices in each partition belongs to $\Pi^3$.
Its complement is the disjoint union of $N$ triangles, so
$\iocp(\overline{G_N})=N$. In particular, Grelier's
Conjecture~1~\cite{grelier2022} is false.

\item\label{item:pi3-eptas}
Let $i\geq0$ be a fixed integer. Given an
$n$-vertex graph $G\in\Pi^3$ satisfying $\iocp(\overline G)\leq i$
and $0<\epsilon<1$, one can deterministically find a clique of size
at least $(1-\epsilon)\omega(G)$ in time
\begin{linenomath}
$$
2^{O_i(\epsilon^{-3}\log(2/\epsilon))}n^{O(1)},
$$
\end{linenomath}  even if a geometric representation is not given.

\end{enumerate}
\end{theorem}

For the first part of Theorem~\ref{thm:pi3}, recall that
a complete $N$-partite graph with three vertices in each
partition consists of $N$ independent sets of size three,
with every pair of vertices from distinct parts being
adjacent. To construct such a graph in $\Pi^3$, we
carefully place two unit balls and one 3-pancake for
each part so that the objects corresponding to the same
part are pairwise disjoint, whereas any two objects
corresponding to distinct parts intersect.

To prove the second part of Theorem~\ref{thm:pi3},
we follow the same approach as in the proof of
Theorem~\ref{thm:clique}. Using the results of
Grelier~\cite{grelier2022}, we show that a vertex $a$
satisfying $|N_G[a]|\leq372\,\omega(G[N_G[a]])$
can be found in polynomial time for every nonempty
graph $G\in\Pi^3$. We take the complement of
$G[N_G[a]]$, which belongs to $\mathcal X(29,1/372,i)$
when $\iocp(\overline G)\leq i$, and apply
Theorem~\ref{thm:x-eptas}. Using the same vertex-deletion
procedure as in the proof of Theorem~\ref{thm:clique},
we obtain the desired deterministic EPTAS.

The deterministic EPTASs for Maximum Clique in Theorem~\ref{thm:clique}
and part~\ref{item:pi3-eptas} of Theorem~\ref{thm:pi3} also extend to
Maximum-Weight Clique with non-negative rational vertex weights. The
running times have the same dependence on $\epsilon$ and $i$, with polynomial
dependence on the total binary encoding length of the input.
Section~\ref{sec:weighted} gives the proof.

\subsection{Organization}
Section~\ref{sec:preliminaries} introduces notation and definitions.
Section~\ref{sec:x-proof} proves Theorem~\ref{thm:x-eptas}, and
Section~\ref{sec:applications} gives its applications to disk and
three-dimensional unit-ball graphs. Section~\ref{sec:additive-proof}
proves Theorem~\ref{thm:additive}. Section~\ref{sec:pi3-proof} proves both parts
of Theorem~\ref{thm:pi3}. Section~\ref{sec:weighted} extends our results to
Maximum-Weight Clique. Section~\ref{sec:conclusion} concludes the paper.

\section{Preliminaries}\label{sec:preliminaries}
We follow West~\cite{D.B.West} for standard graph-theoretic notation and terminology. All graphs are finite, simple, and undirected. For a graph $F$, let $V(F)$ and $E(F)$ denote its vertex and edge sets. For $S\subseteq V(F)$, let $F[S]$ be the subgraph induced by $S$, and write $F-S=F[V(F)\setminus S]$. The complement $\overline F$ has vertex set $V(F)$ and an edge between two distinct vertices exactly when $F$ has no such edge. The \emph{open neighborhood} $N_F(v)$ consists of the vertices adjacent to $v$; the \emph{closed neighborhood} is $N_F[v]=N_F(v)\cup\{v\}$. Put $N_F[S]=\bigcup_{v\in S}N_F[v]$.

An \emph{independent set} is a set of pairwise non-adjacent vertices, and a \emph{clique} is a set of pairwise adjacent vertices. The \emph{independence number} $\alpha(F)$ and the \emph{clique number} $\omega(F)$ are their maximum cardinalities. Thus $\alpha(\overline F)=\omega(F)$. For the input graph $G$, we write $\OPT=\omega(G)$. A \emph{proper coloring} assigns different colors to adjacent vertices, and the \emph{chromatic number} $\chi(F)$ is the minimum number of colors in such a coloring. A graph class is \emph{hereditary} if it is closed under taking induced subgraphs. In particular, all geometric classes considered here are hereditary: deleting objects gives an induced subgraph.

The \emph{odd girth} of $F$ is the length of a shortest odd cycle, or infinity if $F$ is bipartite. A shortest odd cycle is induced. The \emph{induced odd cycle packing number} $\iocp(F)$ is the maximum integer $t$ for which $F$ contains pairwise vertex-disjoint induced odd cycles $C_1,\ldots,C_t$ with no edges between distinct cycles. Requiring the cycles to be induced does not change this parameter, since every odd cycle contains an induced odd cycle. In particular, $\iocp(F)=0$ if and only if $F$ is bipartite. For every induced subgraph $F'$ of $F$, we have $\iocp(F')\leq\iocp(F)$.

A \emph{set system} $(X,\mathcal A)$ consists of a ground set $X$ and a family $\mathcal A\subseteq2^X$. For $A\in\mathcal A$ and $Y\subseteq X$, the intersection $A\cap Y$ is the \emph{trace} of $A$ on $Y$. The family $\mathcal A$ \emph{shatters} $Y$ if every subset of $Y$ occurs as a trace, that is, $\{A\cap Y:A\in\mathcal A\}=2^Y$. For example, a two-element set $\{x,y\}$ is shattered precisely when the traces include $\varnothing$, $\{x\}$, $\{y\}$, and $\{x,y\}$. The \emph{VC dimension} of the set system is the maximum size of a shattered set.

For a graph $F$, its \emph{neighborhood VC dimension}, denoted by $\VC(F)$, is the VC dimension of $(V(F),\{N_F(v):v\in V(F)\})$. Thus $Y\subseteq V(F)$ is shattered if, for every $Z\subseteq Y$, there is a vertex $v\in V(F)$ with $N_F(v)\cap Y=Z$. For every induced subgraph $F'$ of $F$, we have $\VC(F')\leq\VC(F)$. We take the VC dimension of the empty graph to be zero.

Similarly, $\VC(\overline F)$ is the VC dimension of $(V(F),\{N_{\overline F}(v):v\in V(F)\})$. Since $N_{\overline F}(v)=V(F)\setminus N_F[v]$, a set $Y$ is shattered in the complement precisely when each $Z\subseteq Y$ equals $(V(F)\setminus N_F[v])\cap Y$ for some vertex $v$. In general, $\VC(F)$ and $\VC(\overline F)$ need not be equal.
For example, $\VC(K_2)=1$, whereas $\VC(\overline{K_2})=0$.

For sets $A,B$, write $A\triangle B=(A\setminus B)\cup(B\setminus A)$.

We use the graph class introduced by Bonamy and co-authors~\cite{bonamy2021,bonamy2018}.

\begin{definition}[{\cite{bonamy2021}}]\label{def:x-class}
For integers $d,i\geq0$ and $0<\beta\leq1$, let
$\mathcal X(d,\beta,i)$ be the class of finite simple graphs $H$ satisfying
\begin{linenomath}
$$
\VC(H)\leq d,\qquad
\alpha(H)\geq\beta|V(H)|,\qquad
\iocp(H)\leq i.
$$
\end{linenomath}
\end{definition}

If $H\in\mathcal X(d,\beta,i)$ and $F$ is an induced subgraph of $H$,
then $\VC(F)\leq d$ and $\iocp(F)\leq i$. However,
$\alpha(F)\geq\beta|V(F)|$ need not hold, so $\mathcal X(d,\beta,i)$
is not necessarily hereditary.

A maximum independent set of a bipartite graph can be
computed in polynomial time using maximum
matching~\cite{D.B.West}.  Unless otherwise specified, the constants hidden in the
$O(\cdot)$ notation are absolute constants. A subscript
indicates the parameters on which these constants may
depend.\footnote{For example, $O_{d,i}(f(n))$ denotes an
upper bound of the form $C(d,i)f(n)$, where $C(d,i)$
depends only on $d$ and $i$. A parameter may appear both
in the subscript and in the expression inside the
$O(\cdot)$ notation. For instance, $O_{i,\tau}(n^{i+4})$
denotes an upper bound of the form $C(i,\tau)n^{i+4}$.}

\section{Proof of Theorem~\ref{thm:x-eptas}}\label{sec:x-proof}
We use Theorem~\ref{thm:additive} to prove
Theorem~\ref{thm:x-eptas}. The proof of Theorem~\ref{thm:additive} is in Section~\ref{sec:additive-proof}.

\additivetheorem*

\begin{proof}[Proof of Theorem~\ref{thm:x-eptas}]
If $H$ is empty, return the empty independent set. If $i=0$, then
$H$ is bipartite, and we can find a maximum independent set in polynomial
time using maximum matching~\cite{D.B.West}. Now suppose $i\geq1$.
Apply Theorem~\ref{thm:additive} with
$d'=\max\{1,d\}$ and $\tau=\epsilon\beta$.
Since $0<\epsilon<1$ and $0<\beta\leq1$, we have $0<\tau<1$.
The returned independent set $S$ satisfies
\begin{linenomath}
$$
|S|\geq\alpha(H)-\epsilon\beta n
      \geq\alpha(H)-\epsilon\alpha(H)
      =(1-\epsilon)\alpha(H),
$$
\end{linenomath}
where the second inequality uses $\alpha(H)\geq\beta n$.
Since $\beta$ is fixed, setting $\tau=\epsilon\beta$ in the running time of
Theorem~\ref{thm:additive} gives
$2^{O_{d,\beta,i}(\epsilon^{-3}\log(2/\epsilon))}n^{O(1)}$.
\end{proof}

\section{Applications of Theorem~\ref{thm:x-eptas}}\label{sec:applications}
We apply Theorem~\ref{thm:x-eptas} to Maximum Clique on the
geometric classes considered in the introduction.
We first give a general approach using closed neighborhoods.
We then prove Theorem~\ref{thm:clique} for disk graphs and
three-dimensional unit-ball graphs. The same approach is
used in Section~\ref{sec:pi3-eptas} to prove the second
part of Theorem~\ref{thm:pi3}.

\subsection{Approximating Maximum Clique using closed neighborhoods}
\label{sec:local-reduction}
Suppose that every nonempty induced subgraph $J$ of the input graph
contains a vertex $v$ such that $|N_J[v]|$ is at most a fixed constant
times $\omega(J[N_J[v]])$. We use Theorem~\ref{thm:x-eptas} on the
complements of these induced subgraphs to approximate a maximum clique.

\begin{lemma}\label{lem:local-reduction}
Let $d,i\geq0$ be fixed integers and let $c\geq1$ be a fixed constant.
Let $G$ be an $n$-vertex graph with $\VC(\overline G)\leq d$ and
$\iocp(\overline G)\leq i$. Suppose that, in every nonempty induced
subgraph $J$ of $G$, one can find in polynomial time a vertex $v$ such that
\begin{linenomath}
$$
|N_J[v]|\leq c\,\omega(J[N_J[v]]).
$$
\end{linenomath}
Then, for every $0<\epsilon<1$, one can deterministically find a clique
of $G$ of size at least $(1-\epsilon)\omega(G)$ in time
$2^{O_{d,c,i}(\epsilon^{-3}\log(2/\epsilon))}n^{O(1)}$.
\end{lemma}
\begin{proof}
Return the empty clique if $G$ is empty. Otherwise, set $J=G$.
In each iteration, choose a vertex $v\in V(J)$ such that
$|N_J[v]|\leq c\,\omega(J[N_J[v]])$, and put $B=J[N_J[v]]$ and
$H=\overline B$. Let $S=V(B)$. Since $B=G[S]$, we have
$H=\overline{G[S]}=\overline G[S]$. Thus $H$ is an induced subgraph of
$\overline G$. Neither the neighborhood VC dimension nor the induced odd
cycle packing number increases when taking an induced subgraph. Hence
$\VC(H)\leq\VC(\overline G)\leq d$ and
$\iocp(H)\leq\iocp(\overline G)\leq i$. Moreover,
\begin{linenomath}
$$
\alpha(H)=\omega(B)\geq |V(B)|/c=|V(H)|/c.
$$
\end{linenomath}
Thus $H\in\mathcal X(d,1/c,i)$. Apply Theorem~\ref{thm:x-eptas} with error parameter $\epsilon$ to $H$.
The returned independent set is a clique $K_B$ of $B$. Record $K_B$. Delete only the selected vertex
$v$, setting $J=J-v$, and repeat until $J$ is empty.
Return a largest recorded clique.

Fix a maximum clique $K$ of the original graph $G$. At the first iteration
selecting a vertex $v\in K$, no vertex of $K$ has been deleted.
Since $K$ is a clique, $K\subseteq N_J[v]$, so $\omega(B)=\omega(G)$.
The clique recorded at this iteration has size at least
$(1-\epsilon)\omega(B)=(1-\epsilon)\omega(G)$.
Since the algorithm returns a largest recorded clique, its output has
size at least $(1-\epsilon)\omega(G)$. Each iteration deletes exactly one
vertex from $J$, so there are $n$ iterations. Each iteration makes one call
to the algorithm of Theorem~\ref{thm:x-eptas} with $\beta=1/c$ on a graph
with at most $n$ vertices. Finding $v$ and constructing $B$ and $\overline B$
take polynomial time. This gives total time
$2^{O_{d,c,i}(\epsilon^{-3}\log(2/\epsilon))}n^{O(1)}$.
\end{proof}

The following lemma bounds the number of vertices of a graph $B$ in terms
of its clique number, provided its independence number and the ratio
$\chi(B)/\omega(B)$ are bounded. We use it for the graphs $B=J[N_J[v]]$
obtained from disk graphs and graphs in $\Pi^3$.

\begin{lemma}\label{lem:color-density}
Let $B$ be a graph with $\alpha(B)\leq s$ and $\chi(B)\leq a \omega(B)$,
where $s,a\geq1$. Then $|V(B)|\leq as\,\omega(B)$.
\end{lemma}
\begin{proof}
Every color class in a proper coloring is an independent set and therefore
has at most $s$ vertices. Hence
\begin{linenomath}
$$
|V(B)|\leq\alpha(B)\chi(B)\leq as\,\omega(B).
$$
\end{linenomath}
The coloring is used only to prove this inequality and need not be computed.
\end{proof}

\subsection{Disk and three-dimensional unit-ball graphs}\label{sec:clique-proof}
We first bound the size of closed neighborhoods in disk and
three-dimensional unit-ball graphs.

For disk graphs, we use the following two propositions.

\begin{proposition}[{\cite{bonamy2021}}]\label{prop:disk-local}
Every nonempty disk graph $J$ has a vertex $v$ satisfying
$\alpha(J[N_J(v)])\leq6$.
\end{proposition}
This follows by choosing a disk of minimum radius in a representation
of $J$ and dividing the centers of the disks intersecting it into six
angular sectors. Every sector gives a clique; see Bonamy, Bonnet, Bousquet, Charbit, Giannopoulos, Kim, Rz\k{a}\.{z}ewski, Sikora, and Thomass\'{e}~\cite{bonamy2021}. Consequently, an independent set in the
open neighborhood has size at most six.

\begin{proposition}[{\cite{malesinska1998}}]\label{prop:disk-color}
Every disk graph $J$ satisfies $\chi(J)\leq6\omega(J)$.
\end{proposition}
This follows from the coloring bound of Malesi\'nska, Piskorz, and
Wei\ss{}enfels~\cite{malesinska1998}. In fact, for $\omega(J)\geq2$,
the stronger bound $\chi(J)\leq6\omega(J)-6$ is known.

\begin{corollary}\label{cor:disk-local}
Let $G$ be a nonempty disk graph. There exists a vertex $a\in V(G)$ such that
\begin{linenomath}
$$
|N_G[a]|\leq36\omega(G[N_G[a]]).
$$
\end{linenomath}
Moreover, every vertex $a$ satisfying $\alpha(G[N_G(a)])\leq6$ satisfies
the above inequality, and such a vertex can be found in polynomial time using
only the input graph.
\end{corollary}

\begin{proof}
Proposition~\ref{prop:disk-local} guarantees a vertex $a$ with
$\alpha(G[N_G(a)])\leq6$. For any such vertex, put $B=G[N_G[a]]$.
Since $a$ is adjacent to every other vertex of $B$, an independent set of
$B$ either consists of $a$ alone or lies in $N_G(a)$. Thus $\alpha(B)\leq6$.
Proposition~\ref{prop:disk-color} gives $\chi(B)\leq6\omega(B)$, and
Lemma~\ref{lem:color-density} yields $|N_G[a]|=|V(B)|\leq36\omega(B)$.

To find such a vertex, for each $a\in V(G)$ enumerate the seven-element
subsets of $N_G(a)$ and test whether any of them is independent. Return a
vertex $a$ for which none is independent. Proposition~\ref{prop:disk-local}
guarantees the existence of such a vertex. Since seven is fixed, this
search takes polynomial time.
\end{proof}

For three-dimensional unit-ball graphs, Bonamy and co-authors~\cite{bonamy2021,bonamy2018} observed that every open
neighborhood can be partitioned into at most $30$ cliques.

\begin{proposition}[{\cite{bonamy2021}}]\label{prop:unit-local}
Let $G$ be a three-dimensional unit-ball graph. For every vertex $a\in V(G)$,
the closed neighborhood $N_G[a]$ can be partitioned into at most $30$ cliques.
Consequently,
\begin{linenomath}
$$
|N_G[a]|\leq30\omega(G[N_G[a]]).
$$
\end{linenomath}
\end{proposition}
\begin{proof}
If $a$ is isolated, $N_G[a]=\{a\}$ is a clique. Otherwise, add $a$ to one
part of a partition of $N_G(a)$ into at most $30$ cliques. This gives the
required partition of $N_G[a]$. Each part has at most $\omega(G[N_G[a]])$ vertices.
\end{proof}

We also need bounds on VC dimension and induced odd cycle packing number
for the complements of disk graphs and three-dimensional unit-ball graphs.
For comparison, we first recall the open-neighborhood VC-dimension bound
from previous work~\cite{bonamy2021}.

\begin{proposition}[{\cite{aronov2021,bonamy2021}}]\label{prop:geometric-open-vc}
If $G$ is a disk graph or a three-dimensional unit-ball graph, then
$\VC(G)\leq4$.
\end{proposition}

For our algorithm, we also need the corresponding bound for the complement.
The bound follows from the geometry of closed neighborhoods.

The following folklore bound on the VC dimension of the
complements of disk graphs and three-dimensional unit-ball
graphs was also used by Bonamy and co-authors~\cite{bonamy2021} in their approximation schemes.

\begin{proposition}[folklore]\label{prop:geometric-vc}
If $G$ is a disk graph or a three-dimensional unit-ball graph, then
$\VC(\overline G)\leq4$.
\end{proposition}

We also use the following bound on the induced odd cycle packing number.
\begin{theorem}[{\cite{bonnet2018,bonamy2018,bonamy2021}}]\label{thm:geometric-odd}
If $G$ is a disk graph or a three-dimensional unit-ball graph, then
$\iocp(\overline G)\leq 1$.
\end{theorem}
The disk-graph case was established by Bonnet, Giannopoulos, Kim, Rz\k{a}\.{z}ewski, and Sikora~\cite{bonnet2018},
and the three-dimensional unit-ball case by Bonamy and co-authors~\cite{bonamy2021,bonamy2018}.

We now show that Lemma~\ref{lem:local-reduction} applies to disk graphs
and three-dimensional unit-ball graphs. We apply the algorithm of
Theorem~\ref{thm:x-eptas} only to graphs of the form $\overline B$, where
$B=J[N_J[v]]$. The complement $\overline G$ of the input graph need not
satisfy $\alpha(\overline G)\geq\beta n$ for any fixed positive $\beta$:
$n$ pairwise disjoint disks give an edgeless graph $G$ with
$\alpha(\overline G)=1$.

\begin{proof}[Proof of Theorem~\ref{thm:clique}]
Proposition~\ref{prop:geometric-vc} and Theorem~\ref{thm:geometric-odd} give
$\VC(\overline G)\leq4$ and $\iocp(\overline G)\leq1$ in both cases.

Suppose first that $G$ is a disk graph. Every induced subgraph is also
a disk graph. In a nonempty induced subgraph $J$,
we can use Corollary~\ref{cor:disk-local} to find a vertex $v$ such that
$B=J[N_J[v]]$ satisfies $|V(B)|\leq36\omega(B)$. Since $\overline B$ is an
induced subgraph of $\overline G$, we have $\VC(\overline B)\leq4$ and
$\iocp(\overline B)\leq1$. Also,
$\alpha(\overline B)=\omega(B)\geq|V(B)|/36$.
Thus $\overline B\in\mathcal X(4,1/36,1)$.
Apply Lemma~\ref{lem:local-reduction} with $d=4$, $i=1$, and $c=36$.
The searches for $v$ test independent sets of size seven in each
candidate neighborhood and take $O(n^9)$ time over all iterations.

Now suppose that $G$ is a three-dimensional unit-ball graph. The same
is true of every induced subgraph $J$. By
Proposition~\ref{prop:unit-local}, any vertex $v\in V(J)$ satisfies
$|N_J[v]|\leq30\omega(J[N_J[v]])$.
For $B=J[N_J[v]]$, we have $\alpha(\overline B)=\omega(B)\geq|V(B)|/30$.
Since $\overline B$ is an induced subgraph of $\overline G$, we also have
$\VC(\overline B)\leq4$ and $\iocp(\overline B)\leq1$.
Therefore $\overline B\in\mathcal X(4,1/30,1)$.
Apply Lemma~\ref{lem:local-reduction} with $d=4$, $i=1$, and $c=30$,
choosing vertices in their input order.

In both cases, Lemma~\ref{lem:local-reduction} gives a clique of size at
least $(1-\epsilon)\omega(G)$ in
$2^{O(\epsilon^{-3}\log(2/\epsilon))}n^{O(1)}$ time. The algorithm uses only
the input graph; it does not compute the clique partitions or colorings.

If the input is a disk graph or a three-dimensional unit-ball graph but
we are not told which, run both algorithms and return a largest clique
found. Stop the disk-graph algorithm if there is no vertex $v$ with
$\alpha(J[N_J(v)])\leq6$. In both algorithms, every $\overline B$ is an
induced subgraph of $\overline G$ and therefore satisfies
$\VC(\overline B)\leq4$ and $\iocp(\overline B)\leq1$.
Even if $\alpha(\overline B)\geq\beta|V(B)|$ fails for the value of $\beta$
used by one algorithm, the algorithm of Theorem~\ref{thm:x-eptas} still
returns an independent set of $\overline B$ in the stated time. Every such set
is a clique of $G$. At least one of the two algorithms satisfies all the
conditions of Lemma~\ref{lem:local-reduction}, and so returns a
$(1-\epsilon)$-approximation.
\end{proof}

\section{Proof of Theorem~\ref{thm:additive}}\label{sec:additive-proof}
We now prove Theorem~\ref{thm:additive}. Throughout the proof, $n$ denotes
the number of vertices of the input graph.

We first recall two known results.

We use the following form of Haussler's packing theorem~\cite{haussler1995}.

\begin{theorem}[{\cite{haussler1995}}]\label{thm:packing}
For every integer $d\geq1$, there is a constant $C_d$ with the following property.
Let $(X,\mathcal A)$ be a set system of VC dimension at most $d$ on a nonempty
finite set $X$. If $0<\eta<1$ and $\mathcal B\subseteq\mathcal A$ satisfies
$|A\triangle B|>\eta|X|$ for all distinct $A,B\in\mathcal B$, then
$|\mathcal B|\leq C_d\eta^{-d}$.
\end{theorem}

In particular, if $\VC(F)\leq d$ and $R\subseteq V(F)$ has
$|N_F(r)\triangle N_F(r')|>\eta|V(F)|$ for all distinct $r,r'\in R$,
then $|R|\leq C_d\eta^{-d}$. The inequality $|N_F(r)\triangle N_F(r')|>\eta|V(F)|$ ensures that
the neighborhoods of distinct vertices in $R$ are distinct sets.

Dvo\v{r}\'ak and Pek\'arek~\cite{dvorak2023} gave an approximation
algorithm for Maximum-Weight Independent Set on graphs with bounded
induced odd cycle packing number and sufficiently large odd girth.
The following proposition states their result for unweighted graphs.

\begin{proposition}[{\cite{dvorak2023}}]\label{prop:odd-girth}
Let $j\geq0$ and $b\geq1$ be integers. Given a graph $F$ with
$\iocp(F)\leq j$ and odd girth at least $2b(8b-3)$, one can deterministically
find an independent set $S$ satisfying
\begin{linenomath}
$$
|S|\geq(1-j/b)\alpha(F)
$$
\end{linenomath}
in time $O((2b)^j|V(F)|^3)$. For $j=0$, the guarantee is exact.
\end{proposition}

Their algorithm reduces the induced odd cycle packing number and uses
an exact algorithm for Maximum Independent Set on bipartite graphs. We
use the algorithm of Proposition~\ref{prop:odd-girth} in our proof.

The recursive algorithm uses the following three lemmas. In their
applications, $n$ is the number of vertices of the input graph.
For a graph $F$, an integer $n\geq1$, and $0<\eta<1$, we call a vertex
$r\in V(F)$ a \emph{representative} of $u\in V(F)$, and say that $r$
\emph{represents} $u$, if $|N_F(u)\triangle N_F(r)|\leq\eta n$.

\begin{lemma}\label{lem:representatives}
Let $d,n\geq1$ be integers, let $0<\eta<1$, and let $F$ be a nonempty
graph with $|V(F)|\leq n$ and $\VC(F)\leq d$. For every
$D\subseteq V(F)$, one can find in $O(|V(F)|^3)$ time a set
$R\subseteq D$ of size at most $C_d\eta^{-d}$ such that every vertex
$u\in D$ has a representative in $R$.
\end{lemma}
\begin{proof}
Scan the vertices of $D$ in any fixed order, starting with $R=\varnothing$, and add
a vertex $u\in D$ to $R$ exactly when $|N_F(u)\triangle N_F(r)|>\eta n$ for every
current $r\in R$. Every vertex added to $R$ represents itself. If a vertex $u\in D$ is not
added to $R$, then $|N_F(u)\triangle N_F(r)|\leq\eta n$ for some
$r\in R$ at the time $u$ is scanned. Since no vertex is removed from $R$,
every vertex of $D$ has a representative in the final set $R$.

By construction, $|N_F(r)\triangle N_F(r')|>\eta n\geq\eta\,|V(F)|$ for distinct
$r,r'\in R$. Since $\VC(F)\leq d$,
Theorem~\ref{thm:packing} gives $|R|\leq C_d\eta^{-d}$. Computing $R$ takes
$O(|V(F)|^3)$ time.
\end{proof}

The next lemma shows that selecting a representative $r$ of a vertex
$u$ in an independent set $I$ decreases the size of $I$ by at most $\eta n$,
even if $r$ does not belong to $I$.

\begin{lemma}\label{lem:replacement}
Let $F$ be a graph, let $n\geq1$ be an integer, and let $0<\eta<1$.
Let $I$ be an independent set of $F$, let $u\in I$, and let
$r\in V(F)$ satisfy $|N_F(u)\triangle N_F(r)|\leq\eta n$.
Then $\{r\}\cup(I\setminus N_F[r])$ is independent and has size at least
$|I|-\eta n$.
\end{lemma}
\begin{proof}
Let $J=\{r\}\cup(I\setminus N_F[r])$. The set $I\setminus N_F[r]$ is independent,
being a subset of $I$, and contains no neighbor of $r$. Hence $J$ is independent.
Since $u\in I$ and $I$ is independent, $I\cap N_F(u)=\varnothing$. Therefore
$I\cap N_F(r)\subseteq N_F(r)\setminus N_F(u)\subseteq N_F(u)\triangle N_F(r)$, and
so $|I\cap N_F(r)|\leq\eta n$. Moreover, $N_F[r]=N_F(r)\cup\{r\}$ and $r\in J$, so
$I\setminus N_F(r)\subseteq J$. Consequently,
$
|J|\geq |I\setminus N_F(r)|=|I|-|I\cap N_F(r)|\geq |I|-\eta n.
$
\end{proof}

The third lemma handles graphs in which all neighborhoods are small.
We repeatedly delete the closed neighborhood of a short odd cycle and
then apply Proposition~\ref{prop:odd-girth} to the remaining graph.

\begin{lemma}\label{lem:small-neighborhoods}
Let $n,b\geq1$ and $j\geq0$ be integers, let $\rho\geq1/b$, and put
$\ell=16b^2$ and $\delta=\rho/\ell$.
Let $F$ be a graph with $|V(F)|\leq n$, $\iocp(F)\leq j$, and
$|N_F(v)|<\delta n$ for every $v\in V(F)$.
One can deterministically find an independent set of size at least
$\alpha(F)-j\rho n$ in time $(2b)^{O(j)}n^{O(1)}$.
\end{lemma}

\begin{proof}
If $F$ is empty, return the empty set. Otherwise, set $F_0=F$ and repeat the
following step for $i=0,1,\dots$ until the procedure stops. If $F_i$ has an odd cycle of length at most $\ell$,
let $C_i$ be a shortest odd cycle of $F_i$ and set $F_{i+1}=F_i-N_{F_i}[V(C_i)]$.
Otherwise, stop and let $t=i$.

Every vertex of $C_i$ has a neighbor on $C_i$, so $N_{F_i}[V(C_i)]$ is the union of
the open neighborhoods $N_{F_i}(v)$ for $v\in V(C_i)$. Since $F_i$ is an induced
subgraph of $F$, we have $|N_{F_i}(v)|\leq |N_F(v)|<\delta n$ for every
$v\in V(F_i)$. As $C_i$ has at most $\ell$ vertices,
\begin{linenomath}
$$
|N_{F_i}[V(C_i)]|\leq\sum_{v\in V(C_i)}|N_{F_i}(v)|<\ell\delta n=\rho n.
$$
\end{linenomath}
Since $C_i$ is a shortest odd cycle, it is induced.
No vertex of $F_{i+1}$ belongs to $C_i$ or is adjacent to a vertex of
$C_i$. Thus, adding $C_i$ to a maximum induced odd cycle packing of
$F_{i+1}$ gives an induced odd cycle packing of $F_i$ of size
$\iocp(F_{i+1})+1$. Hence $\iocp(F_{i+1})\leq\iocp(F_i)-1$. Since $\iocp(F_0)\leq j$ and $\iocp(F_t)\geq0$, the
procedure stops after $t\leq j$ steps with $\iocp(F_t)\leq j-t$. Let $I$ be a
maximum independent set of $F$. The set $I\cap V(F_t)$ is independent in
$F_t$, and $I\setminus V(F_t)$ is contained in the $t$ deleted sets, each of size
less than $\rho n$. Hence $\alpha(F_t)\geq\alpha(F)-t\rho n$.

When the procedure stops, $F_t$ has no odd cycle of length at most $\ell$, so the odd
girth of $F_t$ is greater than $\ell=16b^2\geq2b(8b-3)$.
If $F_t$ is empty, then $\alpha(F)\leq t\rho n\leq j\rho n$, so the
empty set satisfies the required bound.
Otherwise, Proposition~\ref{prop:odd-girth} with packing bound $j-t$
returns an independent set $S$ of $F_t$, which is also independent in $F$, with
\begin{linenomath}
$$
|S|\geq\Bigl(1-\frac{j-t}{b}\Bigr)\alpha(F_t)
\geq\alpha(F_t)-(j-t)\rho n
\geq\alpha(F)-j\rho n.
$$
\end{linenomath}
The second inequality uses $1/b\leq\rho$ and $\alpha(F_t)\leq n$, and the third
uses $\alpha(F_t)\geq\alpha(F)-t\rho n$.

A shortest odd cycle can be found in polynomial time, and at most $j$ cycles
are deleted. Proposition~\ref{prop:odd-girth} runs in time $(2b)^{O(j)}n^{O(1)}$.
Hence the total running time is $(2b)^{O(j)}n^{O(1)}$.
\end{proof}

\begin{proof}[Proof of Theorem~\ref{thm:additive}]
If $H$ is empty, return the empty independent set. Otherwise, fix
$n=|V(H)|>0$ for the entire algorithm, and let
\begin{linenomath}
$$
b=\ceil{2i/\tau},\quad \ell=16b^2,\quad \rho=\frac{\tau}{2i},
\quad \delta=\frac{\rho}{\ell},\quad \eta=\frac{\tau\delta}{2}.
$$
\end{linenomath}
We have $1/b\leq\rho$ and $0<\eta<1$. These parameters and $n$ remain fixed
throughout the algorithm. Every graph $F$ considered below is an induced
subgraph of $H$, so $\VC(F)\leq d$ and $\iocp(F)\leq i$.

We now define the branching algorithm. For every nonempty induced subgraph $F$ of $H$, put
\begin{linenomath}
$$
D(F)=\{v\in V(F):|N_F(v)|\geq\delta n\}.
$$
\end{linenomath}
Let $A(F)$ denote the independent set returned by the recursive algorithm
on $F$. First apply Lemma~\ref{lem:small-neighborhoods} with $j=i$ to
$F-D(F)$, and denote the resulting independent set by $S_0$.
For every $v\in V(F)\setminus D(F)$, we have
$|N_{F-D(F)}(v)|\leq|N_F(v)|<\delta n$. The graph $F-D(F)$ also has induced
odd cycle packing number at most $i$. Therefore the lemma gives
$|S_0|\geq\alpha(F-D(F))-i\rho n=\alpha(F-D(F))-(\tau/2)n$.
Next compute a set $R\subseteq D(F)$ using Lemma~\ref{lem:representatives}.
For every $r\in R$, recursively compute the independent set
$A(F-N_F[r])$ and form $\{r\}\cup A(F-N_F[r])$.
Return a largest independent set among $S_0$ and these $|R|$ sets.
Set $A(\varnothing)=\varnothing$.

Every set considered by the algorithm is independent in $F$: $S_0$ is
independent in $F-D(F)$, and every recursive set $A(F-N_F[r])$ contains
neither $r$ nor any neighbor of $r$. Since $R\subseteq D(F)$,
$|N_F[r]|\geq\delta n$ for every $r\in R$. Thus each recursive call deletes
at least $\delta n$ vertices, and the recursion terminates. By induction on $h(F)=\floor{|V(F)|/(\delta n)}$, we show that
\begin{linenomath}
$$
|A(F)|\geq\alpha(F)-\bigl(h(F)\eta+\tau/2\bigr)n.
$$
\end{linenomath}
The inequality holds for the empty graph. If $h(F)=0$, then
$|V(F)|<\delta n$, so $D(F)=\varnothing$. The algorithm returns $S_0$, with
$|S_0|\geq\alpha(F)-(\tau/2)n$, as required. Now suppose $h(F)>0$ and fix
a maximum independent set $I$ of $F$. If $I\cap D(F)=\varnothing$, then
$I$ is an independent set of $F-D(F)$, so
$\alpha(F-D(F))=\alpha(F)$. Hence $|A(F)|\geq|S_0|\geq\alpha(F)-(\tau/2)n$,
which proves the inequality in this case.

Otherwise, choose $u\in I\cap D(F)$ and its representative $r$. For $F'=F-N_F[r]$, we have $h(F')\leq h(F)-1$. Lemma~\ref{lem:replacement} gives $1+\alpha(F')\geq\alpha(F)-\eta n$. By the induction hypothesis for $F'$, the independent set returned by
this recursive call, together with $r$, satisfies
\begin{linenomath}
$$
\begin{aligned}
1+|A(F')|
&\geq 1+\alpha(F')-\bigl(h(F')\eta+\tau/2\bigr)n\\
&\geq\alpha(F)-\bigl((h(F')+1)\eta+\tau/2\bigr)n\\
&\geq\alpha(F)-\bigl(h(F)\eta+\tau/2\bigr)n.
\end{aligned}
$$
\end{linenomath}
This completes the induction. Since $h(H)\leq1/\delta$, we have
$|A(H)|\geq\alpha(H)-(\eta/\delta+\tau/2)n=\alpha(H)-\tau n$.

For the running time, the recursion depth is at most $\floor{1/\delta}$, and Lemma~\ref{lem:representatives} gives at most $C_d\eta^{-d}$ recursive children at each node. For fixed $d$ and $i$, we have $b=O_i(\tau^{-1})$, $\ell=O_i(\tau^{-2})$, $1/\delta=O_i(\tau^{-3})$, and $1/\eta=O_i(\tau^{-4})$. Thus the number of nodes is at most
\begin{linenomath}
$$
(C_d\eta^{-d}+1)^{\floor{1/\delta}+1}
=2^{O_{d,i}(\tau^{-3}\log(2/\tau))}.
$$
\end{linenomath}
At each node, computing $R$ takes polynomial time, and computing $S_0$
takes $(2b)^{O(i)}n^{O(1)}$ time by Lemma~\ref{lem:small-neighborhoods}.
Since $b=O_i(\tau^{-1})$, this is
$2^{O_i(\log(2/\tau))}n^{O(1)}$. Multiplying by the bound on the number of
nodes gives total time $2^{O_{d,i}(\tau^{-3}\log(2/\tau))}n^{O(1)}$.

The algorithm returns an independent set, not just its size.
\end{proof}

\section{Proof of Theorem~\ref{thm:pi3}}\label{sec:pi3-proof}

\subsection{A counterexample to Grelier's conjecture}\label{sec:pi3-counterexample}
We describe the construction for part~\ref{item:pi3-counterexample} of
Theorem~\ref{thm:pi3}.

Fix an integer $N\geq1$, and let $\mathcal U$ be the closed unit ball
centered at the origin in $\mathbb R^3$.
For nonempty compact sets $S,T\subseteq\mathbb R^3$, write
$\operatorname{dist}(S,T)=\min\{\|s-t\|:s\in S,\ t\in T\}$.

The \emph{core} of the unit ball $\{a\}+\mathcal U$ is the point $a$, and the core of the 3-pancake $D+\mathcal U$ is the disk $D$. We construct $N$ triples
of cores, each consisting of two points and a disk in the plane $z=0$. 
Put
\begin{linenomath}
$$
x_i=\frac{19}{10}+\frac{i}{20(N+1)}
\qquad (1\leq i\leq N).
$$
\end{linenomath}
Thus the $x_i$ are distinct and lie in $(19/10,39/20)$.
For $x$ in this interval, define
\begin{linenomath}
$$
s(x)=\frac{x^2}{2},\qquad
y(x)=\sqrt{\frac{x^4}{4}-3},\qquad
z(x)=\sqrt{4-\frac{x^4}{4}}.
$$
\end{linenomath}
Let $r(x)$ be the unique positive root of $Q_x(r)=(x^2-1)r^2-x^2r-3=0$,
and put $p(x)=x(1-r(x))$.
Write $s_i=s(x_i)$, $y_i=y(x_i)$, $z_i=z(x_i)$, $r_i=r(x_i)$, and
$p_i=p(x_i)$. Define
\begin{linenomath}
$$
a_i=(x_i,y_i,z_i),\qquad b_i=(x_i,-y_i,-z_i),\qquad
D_i=\{(u,v,0):(u-p_i)^2+v^2\leq r_i^2\}.
$$
\end{linenomath}

Let $\mathcal C_i=\{\{a_i\},\{b_i\},D_i\}$ be the $i$th triple
of cores, and define
\begin{linenomath}
$$
M=\max\bigl(\{1\}\cup
\{\operatorname{dist}(S,T):S\in\mathcal C_i,\ T\in\mathcal C_j,
\ 1\leq i\ne j\leq N\}\bigr).
$$
\end{linenomath}
We prove below that $1\leq M<2$, so we may choose $1<\lambda<2/M$.
The final objects are
\begin{linenomath}
$$
A_i=\{\lambda a_i\}+\mathcal U,\qquad
B_i=\{\lambda b_i\}+\mathcal U,\qquad
P_i=\lambda D_i+\mathcal U
\qquad(1\leq i\leq N).
$$
\end{linenomath}
Here $A_i$ and $B_i$ are unit balls, and $P_i$ is a 3-pancake.
We scale only the centers of the two unit balls and the defining disk of
the 3-pancake. The radius of the ball $\mathcal U$ remains one.

\begin{figure}[htbp]
\centering
\includegraphics[width=.82\linewidth]{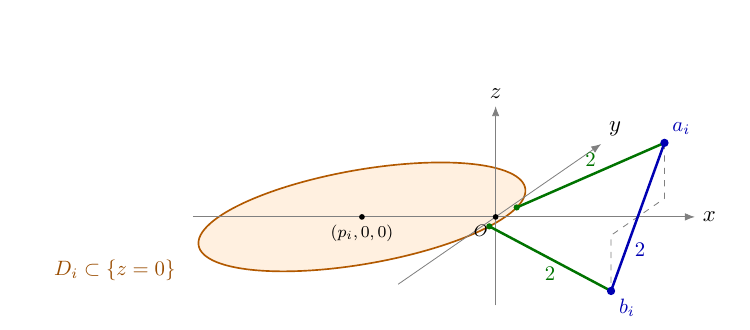}
\caption{One triple of cores in the counterexample to Grelier's
conjecture, before the scaling step. The two point cores $a_i$ and
$b_i$ and the disk core $D_i$ have pairwise distance exactly two.
The final objects are obtained by scaling the cores by $\lambda>1$
and then taking the Minkowski sum with the closed unit ball
$\mathcal U$.}
\label{fig:pi3-counterexample}
\end{figure}

Let $G_N$ be the intersection graph of the indexed family
$\{A_i,B_i,P_i:1\leq i\leq N\}$.
Figure~\ref{fig:pi3-counterexample} illustrates one triple of cores
before the scaling step.

\FloatBarrier

\begin{proof}[Proof of Theorem~\ref{thm:pi3}, part~\ref{item:pi3-counterexample}]
We first check that all parameters are well defined for $19/10<x<39/20$.
The equation $Q_x(r)=0$ has exactly one positive root because its leading
coefficient $x^2-1$ is positive and its constant term is negative.
Moreover,
\begin{linenomath}
$$
Q_x(3/2)=\frac{3x^2}{4}-\frac{21}{4}<0,
\qquad Q_x(2)=2x^2-7>0,
$$
\end{linenomath}
so $3/2<r(x)<2$. The other parameters satisfy
\begin{linenomath}
$$
0<y(x),z(x)<1,\qquad
y(x)^2+z(x)^2=1,\qquad
s(x)^2+z(x)^2=4.
$$
\end{linenomath}

Every disk $D_i$ contains the origin in its relative interior, since
$|p_i|=x_i(r_i-1)<2(r_i-1)<r_i$.

For nonempty compact sets $S,T\subseteq\mathbb R^3$, we use the elementary equivalence
\begin{linenomath}
$$
(S+\mathcal U)\cap(T+\mathcal U)\ne\varnothing
\quad\Longleftrightarrow\quad
\operatorname{dist}(S,T)\leq2.
$$
\end{linenomath}
Indeed, an intersection point gives the distance bound by the triangle
inequality. Conversely, the midpoint of two closest points lies in
both sums when their distance is at most two.

\begin{claim}
For all $i,j$, the distances from $a_i$ and $b_i$ to $D_j$ are equal.
They are exactly two when $i=j$ and strictly less than two when $i\ne j$.
\end{claim}
\begin{claimproof}
Let $\rho_{ij}$ be the distance in the plane from $(x_i,y_i)$ to
$(p_j,0)$. The planar distance from $(x_i,-y_i)$ to $(p_j,0)$ is also $\rho_{ij}$.
The horizontal distance from either projection to $D_j$ is
$\max\{0,\rho_{ij}-r_j\}$, and the vertical distance to the plane $z=0$
is $z_i$. Hence
\begin{linenomath}
$$
\operatorname{dist}(\{a_i\},D_j)^2
=\operatorname{dist}(\{b_i\},D_j)^2
=z_i^2+\max\{0,\rho_{ij}-r_j\}^2.
$$
\end{linenomath}
The definitions and $Q_{x_j}(r_j)=0$ give
\begin{linenomath}
\begin{align*}
\rho_{ij}^2-(r_j+s_i)^2
&=(x_i-x_j(1-r_j))^2-3-r_j^2-r_jx_i^2\\
&=(1-r_j)(x_i-x_j)^2+Q_{x_j}(r_j)\\
&=(1-r_j)(x_i-x_j)^2.
\end{align*}
\end{linenomath}
For $i=j$, this gives $\rho_{ii}=r_i+s_i$, and hence the squared
distance is $z_i^2+s_i^2=4$.
For $i\ne j$, the right-hand side is negative because $r_j>1$.
Thus $\rho_{ij}<r_j+s_i$ and
$\max\{0,\rho_{ij}-r_j\}<s_i$, giving squared distance strictly
less than $z_i^2+s_i^2=4$.
\end{claimproof}
\medskip

\begin{claim}
For every $i$, $\|a_i-b_i\|=2$. For $i\ne j$, all distances between
a point in $\{a_i,b_i\}$ and a point in $\{a_j,b_j\}$ are less than two.
\end{claim}
\begin{claimproof}
Put $h_i=(y_i,z_i)$. Since $\|h_i\|=1$, we have
$\|a_i-b_i\|=2$. For distinct indices,
\begin{linenomath}
$$
\|a_i-b_j\|^2
=(x_i-x_j)^2+\|h_i+h_j\|^2
=4+(x_i-x_j)^2-\|h_i-h_j\|^2.
$$
\end{linenomath}
On the chosen interval, $y'(x)=x^3/(2y(x))>3$.
The mean value theorem gives $|y_i-y_j|>3|x_i-x_j|$, and therefore
\begin{linenomath}
$$
\|a_i-b_j\|^2<4-8(x_i-x_j)^2<4.
$$
\end{linenomath}
The same bound holds for $\|b_i-a_j\|$.
Both coordinates of every $h_i$ are positive, so $h_i\cdot h_j>0$.
Since $\|h_i\|=\|h_j\|=1$, we have
$\|h_i-h_j\|^2=2-2h_i\cdot h_j<2$.
Since $|x_i-x_j|<1/20$, the remaining distances satisfy
\begin{linenomath}
$$
\|a_i-a_j\|^2=\|b_i-b_j\|^2
=(x_i-x_j)^2+\|h_i-h_j\|^2
<\frac1{400}+2<4.
$$
\end{linenomath}
\end{claimproof}
\medskip

The two claims show that the three pairwise distances within each triple
$\mathcal C_i$ are exactly two. The first claim bounds the distances
between points and disks of different triples, and the second bounds
the distances between points of different triples. For disks of different
triples, $\operatorname{dist}(D_i,D_j)=0$ because both disks contain the
origin. Hence all distances between cores of distinct triples are less
than two. It follows that the maximum $M$ satisfies $1\leq M<2$.
For $N=1$, the maximum is taken over $\{1\}$, so $M=1$.
Thus the required choice $1<\lambda<2/M$ exists for every $N\geq1$.

For any two cores $S,T$, we have
$\operatorname{dist}(\lambda S,\lambda T)=\lambda\operatorname{dist}(S,T)$.
The three distances within a triple therefore become $2\lambda>2$,
while all distances between distinct triples are at most
$\lambda M<2$. By the intersection criterion, the three objects
$A_i,B_i,P_i$ are pairwise disjoint, and every object with index $i$
intersects every object with a different index.
Their intersection graph is the complete $N$-partite graph $G_N$
with parts $\{A_i,B_i,P_i\}$.
Thus $G_N\in\Pi^3$ and $\overline{G_N}$ is the disjoint union of
$N$ triangles. These triangles give an induced odd cycle packing of
size $N$, and no larger packing is possible on $3N$ vertices.
Hence $\iocp(\overline{G_N})=N$, disproving the conjecture.
\end{proof}

Part 1 of Theorem~\ref{thm:pi3} shows that there is no
constant $i$ such that $\iocp(\overline G)\leq i$ for every graph
$G\in\Pi^3$. Part 2 gives an EPTAS only for graphs with
$\iocp(\overline G)\leq i$, for each fixed $i$. Grelier~\cite{grelier2022} showed that their conjecture would imply a randomized EPTAS on all of $\Pi^3$.
Our counterexample disproves the conjecture, but does not rule out an EPTAS
on all of $\Pi^3$ obtained by another method.

\subsection{A deterministic EPTAS for a subclass of \texorpdfstring{$\Pi^3$}{Pi3}}\label{sec:pi3-eptas}
To prove part~\ref{item:pi3-eptas} of Theorem~\ref{thm:pi3}, we apply
Lemma~\ref{lem:local-reduction}. We first state Grelier's bounds on VC dimension,
chromatic number, and the independence number of an open neighborhood.
These bounds hold for graphs in $\Pi^3$ without assuming Grelier's
conjecture~\cite{grelier2022}.

\begin{proposition}[{\cite{grelier2022}}]\label{prop:pi3}
Every graph $J\in\Pi^3$ satisfies $\VC(J)\leq28$ and $\chi(J)\leq31\omega(J)$.
Every nonempty graph $J\in\Pi^3$ has a vertex $v$ such that
$\alpha(J[N_J(v)])\leq12$.
\end{proposition}

\begin{corollary}\label{cor:pi3-local}
Let $G\in\Pi^3$ be nonempty. There exists a vertex $a\in V(G)$ such that
\begin{linenomath}
$$
|N_G[a]|\leq372\omega(G[N_G[a]]).
$$
\end{linenomath}
Moreover, every vertex $a$ satisfying $\alpha(G[N_G(a)])\leq12$
satisfies this inequality, and such a vertex can be found in polynomial
time using only the input graph.
\end{corollary}
\begin{proof}
Proposition~\ref{prop:pi3} guarantees a vertex $a$ with
$\alpha(G[N_G(a)])\leq12$. For any such vertex, put $B=G[N_G[a]]$.
Since $a$ is adjacent to all other vertices of $B$, every independent
set of $B$ either consists of $a$ alone or lies in $N_G(a)$.
Thus $\alpha(B)\leq12$. Since $B\in\Pi^3$,
Proposition~\ref{prop:pi3} gives $\chi(B)\leq31\omega(B)$.
Lemma~\ref{lem:color-density} therefore yields
\begin{linenomath}
$$
|N_G[a]|=|V(B)|\leq31\cdot12\,\omega(B)=372\omega(B).
$$
\end{linenomath}
For each $a\in V(G)$, enumerate the $13$-element subsets of $N_G(a)$
and test whether any of them is independent. Return a vertex $a$ for which
none is independent. Proposition~\ref{prop:pi3} guarantees that such a
vertex exists. Since $13$ is fixed, the search takes polynomial time.
\end{proof}

We use the following result, known as the Sauer--Shelah
lemma~\cite{sauer1972}. Let $(X,\mathcal A)$
be a set system with $|X|=m$ and VC dimension at most $d$.
Then
\begin{linenomath}
$$
|\mathcal A|\leq\sum_{j=0}^{d}\binom{m}{j}.
$$
\end{linenomath}
Since restricting a set system to a subset of its ground
set does not increase its VC dimension, for every
$S\subseteq X$ with $|S|=m'$, we have
\begin{linenomath}
$$
|\{A\cap S:A\in\mathcal A\}|
\leq\sum_{j=0}^{d}\binom{m'}{j}.
$$
\end{linenomath}

\begin{lemma}\label{lem:complement-vc}
For every finite simple graph $F$ and every integer
$d\geq0$, if $\VC(F)\leq d$, then
\begin{linenomath}
$$
\VC(\overline F)\leq d+1.
$$
\end{linenomath}
Consequently, $|\VC(F)-\VC(\overline F)|\leq1$.
\end{lemma}

\begin{proof}
If $|V(F)|\leq d+1$, the result follows immediately.
Otherwise, let $S\subseteq V(F)$ be an arbitrary set of
size $m=d+2$. We show that $S$ cannot be shattered by
the open neighborhoods of $\overline F$.

Since $\VC(F)\leq d$, by the Sauer--Shelah lemma,
the number of distinct traces of the open neighborhoods
of $F$ on $S$ satisfies
\begin{linenomath}
$$
|\{N_F(v)\cap S:v\in V(F)\}|
\leq\sum_{j=0}^{d}\binom{m}{j}.
$$
\end{linenomath}

For every vertex $v\in V(F)\setminus S$, we have
\begin{linenomath}
$$
N_{\overline F}(v)\cap S
=S\setminus(N_F(v)\cap S).
$$
\end{linenomath}
Since taking the complement of a subset within $S$
is a bijection on $2^S$, the vertices outside $S$
contribute at most $\sum_{j=0}^{d}\binom{m}{j}$
distinct traces of the open neighborhoods of
$\overline F$ on $S$.

Each vertex in $S$ contributes at most one additional
trace. Since $|S|=m$, these vertices contribute at most
$m$ additional traces. Therefore, using $d=m-2$, we obtain
\begin{linenomath}
$$
\begin{aligned}
|\{N_{\overline F}(v)\cap S:v\in V(F)\}|
&\leq\sum_{j=0}^{d}\binom{m}{j}+m\\
&=2^m-\binom{m}{m-1}-\binom{m}{m}+m\\
&=2^m-1.
\end{aligned}
$$
\end{linenomath}
Thus, fewer than $2^m$ distinct subsets of $S$ occur
as traces of the open neighborhoods of $\overline F$.
Consequently, $S$ is not shattered. Since $S$ was
arbitrary, we have $\VC(\overline F)\leq d+1$.

Taking $d=\VC(F)$ gives
$\VC(\overline F)\leq\VC(F)+1$.
Applying the same argument to $\overline F$ gives
$\VC(F)\leq\VC(\overline F)+1$.
Hence $|\VC(F)-\VC(\overline F)|\leq1$.
\end{proof}

\begin{proof}[Proof of Theorem~\ref{thm:pi3}, part~\ref{item:pi3-eptas}]
Let $G\in\Pi^3$ be the input graph with
$\iocp(\overline G)\leq i$.
If $G$ is empty, return the empty clique. If $i=0$, then
$\overline G$ is bipartite, so a maximum independent set of
$\overline G$ gives a maximum clique of $G$ in polynomial time.
Now suppose $i\geq1$.

Proposition~\ref{prop:pi3} and Lemma~\ref{lem:complement-vc} give
$\VC(\overline G)\leq29$. By assumption, $\iocp(\overline G)\leq i$. The class $\Pi^3$ is hereditary,
so every nonempty induced subgraph $J$ also belongs to $\Pi^3$.
By Corollary~\ref{cor:pi3-local}, we can find in polynomial time a
vertex $v\in V(J)$ with $\alpha(J[N_J(v)])\leq12$. For
$B=J[N_J[v]]$, the same corollary gives $|V(B)|\leq372\omega(B)$.

Let $S=V(B)$. Since $B=G[S]$, its complement $\overline B=\overline G[S]$
is an induced subgraph of $\overline G$. Therefore its VC dimension and
induced odd cycle packing number are at most those of $\overline G$.
Together with $|V(B)|\leq372\omega(B)$, this gives
\begin{linenomath}
$$
\VC(\overline B)\leq29,\qquad
\alpha(\overline B)=\omega(B)\geq |V(B)|/372,\qquad
\iocp(\overline B)\leq i.
$$
\end{linenomath}
Thus $\overline B\in\mathcal X(29,1/372,i)$.
Apply Lemma~\ref{lem:local-reduction} with $d=29$ and $c=372$.
As in the proof of Lemma~\ref{lem:local-reduction}, the algorithm deletes
one selected vertex at each iteration. Fix a maximum clique $K$ of $G$.
At the first iteration that selects a vertex $v\in K$, all vertices of
$K$ are still in $J$, and $K\subseteq N_J[v]$. Thus $\omega(B)=\omega(G)$
at this iteration, and the clique computed in $B$ has size at least
$(1-\epsilon)\omega(G)$.

The search for $v$ takes $O(n^{14})$ time in one iteration:
there are at most $n$ candidate vertices and at most $n^{13}$ subsets
of size $13$ per candidate. Thus all searches take $O(n^{15})$ time.
There are at most $n$ calls to Theorem~\ref{thm:x-eptas}, with
$d=29$ and $\beta=1/372$. The resulting running time is
$2^{O_i(\epsilon^{-3}\log(2/\epsilon))}n^{O(1)}$.
Every step uses only the input graph.
\end{proof}

The dependence on $i$ can also be read from the proof of
Theorem~\ref{thm:additive}. Its parameters satisfy
$b\leq3i/\tau$, $1/\delta\leq288i^3/\tau^3$, and
$1/\eta\leq576i^3/\tau^4$. For fixed $d$, the recursion tree therefore
has at most $2^{O_d(i^3\tau^{-3}\log(2i/\tau))}$ nodes. At each node,
the work takes $(2b)^{O(i)}n^{O(1)}$ time. Since $b\leq3i/\tau$,
the total running time is $2^{O_d(i^3\tau^{-3}\log(2i/\tau))}n^{O(1)}$. Thus, given an upper bound $i\geq1$ on $\iocp(\overline G)$,
the same algorithm for graphs in $\Pi^3$ runs in time
\begin{linenomath}
$$
2^{O(i^3\epsilon^{-3}\log(2i/\epsilon))}n^{O(1)}.
$$
\end{linenomath}

\section{Maximum-Weight Clique}\label{sec:weighted}
The algorithms also extend to Maximum-Weight Clique. Bonamy and co-authors~\cite{bonamy2021} discuss the weighted extension of their
randomized EPTAS; here we describe the changes needed for our deterministic
algorithm. Let $w(v)\geq0$ be the rational weight of a vertex $v$, and put
$w(S)=\sum_{v\in S}w(v)$. Write $\alpha_w(F)$ and $\omega_w(F)$ for the maximum
weights of an independent set and a clique of $F$, respectively. When all
vertex weights equal one, $\omega_w(F)=\omega(F)$. The weights and the
rational approximation parameter are encoded in binary. Let $L$ denote
the total binary encoding length of the input, including the graph, the weights,
and the approximation parameter. Vertices of weight zero may be deleted;
if no vertices remain, the empty set is optimal.

\begin{theorem}\label{thm:weighted}
Let $G$ be a disk graph or a three-dimensional unit-ball graph with
non-negative rational vertex weights. Given only $G$, its vertex weights,
and a rational $0<\epsilon<1$, one can deterministically find a clique of
weight at least $(1-\epsilon)\omega_w(G)$ in time
\begin{linenomath}
$$
2^{O(\epsilon^{-3}\log(2/\epsilon))}L^{O(1)},
$$
\end{linenomath}
where $L$ is the total binary encoding length of the input.
For each fixed integer $i\geq0$, the same guarantee holds for
$G\in\Pi^3$ satisfying $\iocp(\overline G)\leq i$, in time
$2^{O_i(\epsilon^{-3}\log(2/\epsilon))}L^{O(1)}$.
\end{theorem}

\begin{proof}
We may assume that all vertex weights are positive integers. Indeed, we
first delete zero-weight vertices and multiply all remaining weights by
the product of their denominators. This scaling does not change the
approximation ratio. The product, each resulting integer weight, and the
sum of the weights have $O(L)$ bits, and the scaling takes polynomial time
in $L$.

We first extend Theorem~\ref{thm:additive} to a graph $H$ with positive
integer weights, $\VC(H)\leq d$, and $\iocp(H)\leq i$, where $d,i\geq1$.
If $H$ is empty, return the empty independent set. Given a rational
$0<\tau<1$, let $L$ be the binary encoding length of this weighted instance,
including $\tau$. Fix the original total weight $W=w(V(H))>0$ throughout
the recursion, and use the same values of
$b,\ell,\rho,\delta$, and $\eta$ as in its proof. We replace the cardinality of a vertex set by its weight in the objective
function, the neighborhood comparisons, and the approximation error.
We use $W$ in place of $n$ in the inequalities that determine which
vertices are selected and how much weight may be deleted. We retain the
same bounds $d$ on VC dimension and $i$ on induced odd cycle packing
number, and the same bound $\ell$ on the lengths of short odd cycles. Put
\begin{linenomath}
$$
D(F)=\{v\in V(F):w(N_F(v))\geq\delta W\},
$$
\end{linenomath}
and use representatives satisfying
$w(N_F(u)\triangle N_F(r))\leq\eta W$.

Haussler's packing theorem~\cite{haussler1995} applies to an arbitrary
probability measure.
For a nonempty induced subgraph $F$ of $H$, apply it with
$\mu(v)=w(v)/w(V(F))$. Since $w(V(F))\leq W$, a family whose pairwise
neighborhood differences have weight greater than $\eta W$ has at most
$C_d\eta^{-d}$ members. Thus the greedy construction of Lemma~\ref{lem:representatives}, using
weighted symmetric differences, gives a set $R$ of at most
$C_d\eta^{-d}$ representatives. If $I$ is independent and $u\in I$
is represented by $r$, then
\begin{linenomath}
$$
I\cap N_F(r)\subseteq N_F(r)\setminus N_F(u),
$$
\end{linenomath}
so $w(I\cap N_F(r))\leq w(N_F(u)\triangle N_F(r))\leq\eta W$.
The set $\{r\}\cup(I\setminus N_F[r])$ is independent and contains
$I\setminus N_F(r)$. Since the vertex weights are non-negative, its
weight is at least $w(I)-w(I\cap N_F(r))\geq w(I)-\eta W$.
This argument does not require $w(r)\geq w(u)$.

To compute the weighted version of $S_0$, first delete $D(F)$ and consider
the remaining graph. Every open neighborhood of this graph has weight less
than $\delta W$. When we delete the closed neighborhood of an odd cycle
$C$ of length at most $\ell$, the total weight of the deleted vertices is
less than $\ell\delta W=\rho W$. Indeed, every vertex of $C$ has a neighbor on
$C$, and hence $N_F[V(C)]$ is the union of the open neighborhoods of
the vertices of $C$. Each such deletion decreases the induced odd cycle
packing number by at least one. For the remaining graph, use the weighted
large-odd-girth algorithm of Dvo\v{r}\'ak and
Pek\'arek~\cite{dvorak2023}. Their result applies to positive integer
weights. We find a maximum-weight independent set in a bipartite graph by
computing a minimum-weight vertex cover using a minimum cut and taking
its complement. The minimum-cut computation takes polynomial time in
$L$: the capacities can be chosen as the vertex weights and an integer
larger than $W$.

If we delete $t$ short odd cycles together with their closed neighborhoods,
the total weight deleted is at most $t\rho W$. The remaining graph has
induced odd cycle packing number at most $i-t$. The weighted algorithm of
Dvo\v{r}\'ak and Pek\'arek loses at most $(i-t)W/b\leq(i-t)\rho W$ in
this graph. Thus the weighted version of $S_0$ has weight at least
$\alpha_w(F-D(F))-i\rho W=\alpha_w(F-D(F))-\tau W/2$.
For each $r\in R$, the recursive call on $F-N_F[r]$ deletes vertices of
total weight at least $\delta W$, so the recursion depth is at most
$\floor{1/\delta}$. Selecting a representative instead of a vertex of
an unknown maximum-weight independent set loses at most $\eta W$ at each
level. The total loss over a branch is therefore at most
$(\eta/\delta)W=\tau W/2$, in addition to the error in computing $S_0$.
The induction used in Theorem~\ref{thm:additive}, with weights in place
of cardinalities, shows that returning a heaviest independent set among
$S_0$ and all recursive choices gives a set $S$ with
\begin{linenomath}
$$
w(S)\geq\alpha_w(H)-\tau w(V(H)).
$$
\end{linenomath}

We now bound the running time. The number of representatives and the
recursion depth are bounded as in the proof of Theorem~\ref{thm:additive}.
The weights of vertex sets are sums of input weights, so their bit lengths
are polynomial in $L$. The rational thresholds $\delta W$ and $\eta W$
also have bit lengths polynomial in $L$, by the definitions of
$b,\ell,\rho,\delta$, and $\eta$. Thus computing the representatives,
finding short odd cycles, and comparing the weights of independent sets
take polynomial time in $L$. The weighted large-odd-girth algorithm makes
at most $(2b)^{O(i)}$ recursive calls, each involving polynomial-time graph
operations, sums and comparisons of weights, or a polynomial-time minimum-cut
computation. Hence the work at each node of our recursion takes
$(2b)^{O(i)}L^{O(1)}$ time. Multiplying by the bound on the number of nodes
as in the proof of Theorem~\ref{thm:additive} gives total time
$2^{O_{d,i}(\tau^{-3}\log(2/\tau))}L^{O(1)}$.

In particular, if $\VC(H)\leq d$, $\iocp(H)\leq i$, and
$\alpha_w(H)\geq\beta w(V(H))$, then setting $\tau=\epsilon\beta$ gives
an independent set of weight at least
$\alpha_w(H)-\epsilon\beta w(V(H))\geq(1-\epsilon)\alpha_w(H)$.
The inequality $\alpha(H)\geq\beta|V(H)|$ alone does not imply
$\alpha_w(H)\geq\beta w(V(H))$. We prove the latter inequality for the
complements of the graphs $B=J[N_J[v]]$ used in the geometric applications.

It remains to justify the weighted local bounds. We use the following
consequence of a coloring bound. Suppose a hereditary class $\mathcal C$
is closed under replacing a vertex by a clique of copies with the same
neighbors outside that clique, and $\chi(J)\leq a \omega(J)$ for every
$J\in\mathcal C$. If $B\in\mathcal C$ has $\alpha(B)\leq s$, then
\begin{linenomath}
$$
w(V(B))\leq as\,\omega_w(B).
$$
\end{linenomath}
To see this, delete zero-weight vertices and, for each positive integer
$t$, replace every remaining vertex $v$ by a clique of
$m_v=\ceil{tw(v)}$ copies. The resulting graph $B_t$ belongs to
$\mathcal C$, satisfies $\alpha(B_t)\leq s$, and has
$|V(B_t)|=\sum_v m_v$ and
$\omega(B_t)=\max\{\sum_{v\in K}m_v:K\text{ is a clique of }B\}$.
Consequently, $|V(B_t)|\leq s\chi(B_t)\leq as\,\omega(B_t)$.
Dividing by $t$ and letting $t$ tend to infinity proves the claim.
The graphs $B_t$ are used only to prove the inequality
$w(V(B))\leq as\,\omega_w(B)$; the algorithm does not construct them.

For disk graphs and graphs in $\Pi^3$, deleting objects gives induced
subgraphs, and repeating an object replaces its vertex by a clique. Applying the preceding bound with $(a,s)=(6,6)$
and $(a,s)=(31,12)$, respectively, gives
\begin{linenomath}
$$
w(V(B))\leq36\omega_w(B)
\quad\hbox{and}\quad
w(V(B))\leq372\omega_w(B)
$$
\end{linenomath}
for the induced subgraphs used in Theorem~\ref{thm:clique} and
part 2 of Theorem~\ref{thm:pi3}. For a three-dimensional
unit-ball graph, the partition of each closed neighborhood into at most
$30$ cliques directly gives $w(V(B))\leq30\omega_w(B)$.

Apply the weighted additive algorithm with
$\tau=\epsilon/36$, $\epsilon/30$, or $\epsilon/372$, as appropriate,
and return the heaviest recorded clique. Fix a maximum-weight clique $K$ of the input graph $G$. At the first
iteration that selects a vertex $v\in K$, no vertex of $K$ has been deleted,
so $K\subseteq N_J[v]$. Thus $\omega_w(B)=\omega_w(G)$ for
$B=J[N_J[v]]$ at that iteration. The algorithm returns a clique of weight
at least $(1-\epsilon)\omega_w(G)$, since it returns a heaviest recorded
clique. The tests for the selected vertices, and the bounds on
$\VC(\overline B)$ and $\iocp(\overline B)$, do not use the weights.
For disk graphs and three-dimensional unit-ball graphs we use $d=4$
and $i=1$; for graphs in $\Pi^3$ we use $d=29$ and the given bound $i$.
If $i=0$, then $\overline G$ is bipartite, and we solve the weighted problem
exactly using a minimum cut. Otherwise, there are at most $|V(G)|$ calls
to the weighted additive algorithm. Each weighted subgraph and its error
parameter have binary encoding length polynomial in the original input length
$L$, even after scaling the weights. Since the selected vertices can be
found in polynomial time and $|V(G)|\leq L$, the running times are
$2^{O(\epsilon^{-3}\log(2/\epsilon))}L^{O(1)}$ for disk graphs and
three-dimensional unit-ball graphs, and
$2^{O_i(\epsilon^{-3}\log(2/\epsilon))}L^{O(1)}$ for the stated subclass of
$\Pi^3$.
\end{proof}

\section{Conclusion}\label{sec:conclusion}
In this paper, we give a deterministic additive approximation
algorithm for Maximum Independent Set on graphs of bounded
VC dimension and bounded induced odd cycle packing number.
Using this result, we obtain a deterministic EPTAS for
Maximum Clique on disk graphs and three-dimensional unit-ball
graphs, thereby answering the derandomization question
posed in~\cite{bonamy2018,bonamy2021}. We also extend our
results to Maximum-Weight Clique. Our algorithms do not
require a geometric representation.

Furthermore, we disprove Grelier's conjecture~\cite{grelier2022}
by showing that the complements of graphs in $\Pi^3$ can
have arbitrarily large induced odd cycle packing numbers.
We obtain a deterministic EPTAS for Maximum Clique
on graphs in $\Pi^3$ whose complements have bounded induced
odd cycle packing number. Whether Maximum Clique admits
an EPTAS on the entire class $\Pi^3$ remains open.

It remains of interest to remove the VC-dimension assumption
from our deterministic additive approximation algorithm
and to improve the running time of our approximation schemes.
An FPTAS would be a stronger result: for an $n$-vertex graph
with $n\geq1$, setting $\epsilon=1/(2n)$ would force the
returned clique to be optimal. Thus, obtaining an FPTAS
for Maximum Clique on disk graphs or three-dimensional
unit-ball graphs would resolve the long-standing open
problem of polynomial-time solvability on the corresponding
graph class.

\paragraph*{Statement on AI usage} AI was not used to obtain any of the technical results in this article. It was used only for checking typographical and grammatical errors and for sentence modifications.

\bibliography{references}

\end{document}